\documentclass[aps,pre,reprint,superscriptaddress]{revtex4-2}

\usepackage{graphicx} 
\usepackage[T1]{fontenc}
\usepackage[dvipsnames]{xcolor}
\usepackage{hyperref}
\usepackage[normalem]{ulem}
\usepackage{amsmath}
\usepackage{amssymb}
\usepackage{epstopdf}
\usepackage{bm}
\usepackage{textcomp}
\usepackage{siunitx}
\usepackage{upgreek}

\newcommand{\fig}[1]{Fig.~\ref{#1}}
\newcommand{\FIG}[1]{Figure~\ref{#1}}
\newcommand{\eq}[1]{Eq.~\ref{#1}}
\newcommand{\EQ}[1]{Equation~\ref{#1}}
\newcommand{\eqs}[2]{Eqs.~\ref{#1}-\ref{#2}}
\newcommand{\sctn}[1]{\S~\ref{#1}}

\renewcommand{\vec}[1]{\bm{#1}}
\newcommand{\tens}[1]{\underline{\underline{#1}}}

\newcommand{\grad}{\vec{\nabla}}
\newcommand{\laplace}{\nabla^2}
\newcommand{\kb}{k_\textmd{B}}
\newcommand{\kbt}{\kb T}
\newcommand{\timestep}{\delta t}
\newcommand{\Pe}{\textrm{{Pe}}}
\newcommand{\Rey}{\textrm{{Re}}}
\newcommand{\dipole}{\textit{d} }

\newcommand{\swimmerlength}{\ell}
\newcommand{\ehat}{\hat{\vec{e}}}
\newcommand{\fric}{\chi }
\newcommand{\Const}{C }
\newcommand{\ah}{a_\textrm{h} }

\newcommand{\drag}{\zeta}
\newcommand{\brink}{\kappa}
\newcommand{\visc}{\eta}
\newcommand{\mob}{\mu}
\newcommand{\transdiff}{D_\text{T}}
\newcommand{\rotdiff}{D_\text{R}}
\newcommand{\dm}{D_\textrm{mono}}

\renewcommand{\dim}{\mathcal{D}}
\newcommand{\order}[1]{\mathcal{O}\left(#1\right)}
\newcommand{\identitymatrix}{\tens{1}}
\newcommand{\hydrad}{r^*}
\newcommand{\hydradF}{r^{*'}}

\newcommand{\av}[1]{\left\langle #1 \right\rangle}

\newcommand{\abs}[1]{\left| #1 \right|}

\newcommand{\heaviside}[1]{ H\left( #1 \right) }

\newcommand{\nn}{\nonumber}
\newcommand{\ie}{\textit{i.e.}}

\newcommand{\tocite}[1]{\textcolor{cyan}{\textsuperscript{*}}}
\newcommand{\uoe}{School of Physics and Astronomy, University of Edinburgh, EH9 3FD, UK}

\newcommand{\uoeEng}{School of Engineering, University of Edinburgh, EH9 3JL, UK}
\newcommand{\nb}{Niels Bohr Institute, University of Copenhagen, Blegdamsvej 17, DK-2100 Copenhagen, Denmark}

\begin{document}


\title{Two-length Active Dumbbell diPole model for swimming bacteria in viscous and strongly confined fluids}

\author{François de Tournemire}
\affiliation{\uoe}

\author{Ruairí P. Phelan}
\affiliation{\uoe}

\author{Alexander Morozov}
\affiliation{\uoe}

\author{Kristian Thijssen}
\affiliation{\nb}

\author{Gavin Melaugh}
\affiliation{\uoe}
\affiliation{\uoeEng}

\author{Tyler N. Shendruk}
\affiliation{\uoe}

\date{\today}

\begin{abstract}
\noindent
Bacterial swimming is a motility strategy that allows efficient dispersion of cells in bulk fluids and along immersed surfaces. 
Idealized models can fail to reproduce essential features since they neglect significant physical complications, such as differences between cell body and flagella interactions or confinement-induced dissipative effects due to nearby boundaries. 
We propose the Two-length Active Dumbbell diPole (TADPole) as a numerical model that coarse-grains each bacteria while retaining the essential complications of having one length scale associated with the cellular body and another length scale for the much longer flagella. 
Using a particle-based hydrodynamic solver, this model includes thermal noise, hydrodynamic interactions and the effects of strong confinement to the immediate vicinity of no-slip surfaces through a modification to the multi-particle collision dynamics algorithm to account for hydrodynamic screening through a wall-induced effective friction.
We show that the TADPole model allows precise control of the size of the induced hydrodynamic flows on the surrounding fluid and the ability to place the hydrodynamic centre outside of the steric exclusion volume of the cell body. 
We quantify the effect of surface-associated hydrodynamic screening on these quantities. 
The simplicity of the TADPole model makes it amenable to simulate more complex biological aspects of swimming motility near surfaces, and allow future studies to model situations for which interactions on the scale of bacterial flagella are significant.
\end{abstract}

\maketitle

\section{Introduction}
\label{sctn:intro}

\begin{figure*}[tb]
    \centering
    \includegraphics[width=\textwidth]{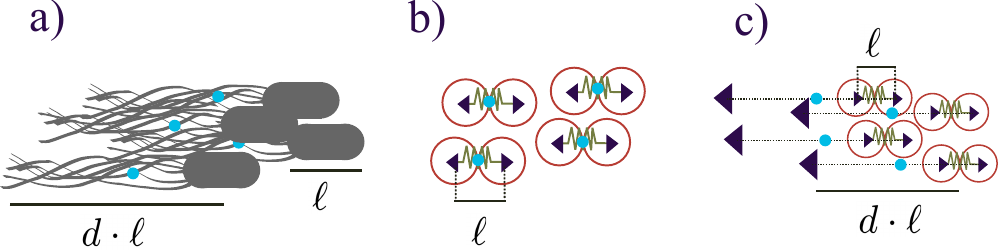}
    \caption{
    {\bf Schematic of bacteria and the TADPole model.}
    {\bf (a)} Flagellated bacterial bodies. 
    {\bf (b)} Swimming bacteria are often modelled as self-propelled anisotropic particles with short-range steric repulsion and long-range dipolar hydrodynamic interactions. 
    The body and dipole sizes are comparable, while the average distance between swimmers is larger. 
    {\bf (c)} The proposed TADPole model has dipole sizes much larger than the excluded volume of the bacterial bodies, which can overlap. 
    In the TADPole model, the hydrodynamic forces balance but are non-localized so that hydrodynamic monopoles can be dominant on short scales. The blue circles denote the centre of the hydrodynamic dipole generated by each swimmer.}
    \label{fig:swarm}
\end{figure*}

Many microscopic organisms exhibit rich motility behaviours that rely on active propulsion~\cite{Wadhwa2022}, and involve environment-dependent propulsive strategies. 
For example, planktonic bacteria swim through viscous fluids~\cite{hu2015}. 
Swimming is crucial for responding and adapting to changing environmental conditions, and allows  microbes to efficiently explore larger frontiers than passive thermal dispersion or surface-associated motility~\cite{Wadhwa2022,Burrows2012,letterman2024}. 
Many bacteria, such as \textit{Vibrio  cholerae}, \textit{Escherichia coli} and \textit{Pseudomonas aeruginosa}, employ long whip-like flagella whose length is larger than the cell bodies and whose rotation propels the cell through viscous fluids (\fig{fig:swarm}a). 

Even within the category of flagellar swimmers, there are different flagellar structures, including monotrichous, amphitrichous, lophotrichous and peritrichous with multiple flagella at various points on the body~\cite{Thormann2022}. 
In peritrichous bacteria, such as \textit{Escherichia coli} and \textit{Bacillus subtilis}, the flagella bundle during swimming~\cite{Nguyen2018,lee2021,Kamdar2023}.
Irrespective of flagellar structure, bacterial swimmers are force free in viscously overdamping fluids, and so the lowest order flow they induce on their surrounding fluid is dipolar. 
While different body shapes and flagella structure may result in higher order effects, they can be viewed as dipolar flows from sufficiently far away~\cite{lauga2009hydrodynamics}.
For this reason, they have been modelled as point dipoles that only interact through the flows they generate~\cite{vskultety2020swimming}. 
Introducing steric repulsion accounts for the fact that swimmer bodies cannot overlap~\cite{zoettl2014,qi2022,wu-zhang2024}. 
This excluded volume is characterised by an associated length scale which is commonly set equal to the dipolar flow length scale with the centre of the dipole colocated within the excluded volume of the bacterial body~\cite{zottl2018simulating,qi2022} (\fig{fig:swarm}b). 

However, this can be a poor approximation for model flagellated species~\cite{beer2019,Darnton2010}, since bacterial flagella can be several times longer than their body. 
For example, \textit{E. coli} have an approximately $1~\si{\micro \meter}$ body length but flagella that are roughly $5-10~\si{\micro \meter}$ long~\cite{Darnton2010}, while \textit{P. aeruginosa} have $1.5-3~\si{\micro \meter}$ body length but flagella that are about $10~\si{\micro \meter}$~\cite{beer2019}. 
These relatively long flagella result in measured dipolar fields for which the centre of the flow lies outside of the body of the bacteria~\cite{hu2015} (\fig{fig:swarm}a). 
Neglecting the physical extent of flagella is a reasonable far-field approximation in the dilute limit. 
As the density of bacteria increases, flagellar overlap occurs and cell bodies can be located within the extent of each others flagella. 
This phenomenon has long been experimentally observed~\cite{copeland2010,hesse2009visualization}, and it has been linked to the collective phenomena of bacterial swarming~\cite{Darnton2010,beer2019}. 
Models for collective dynamics must take both body and flagella size into account to decouple the steric excluded volume from the hydrodynamics, as these two effects occur at different length scales. 
Applying swimming forces away from the steric repulsion range allows for flagellar overlap to be reproduced in simulations.

Similarly, the dissipative role of nearby immersed surfaces, such as the agar on which many model experiments occur, is typically neglected because of the computational cost of simulating hydrodynamic interactions in a thin liquid film resting on a solid, no-slip substrate~\cite{Mathijssen2016}. 
Confinement near no-slip surfaces screens hydrodynamic interactions between cells and results in interactions which decay faster in the far-field limit. 
Strong confinement near solid surfaces has been interpreted as an effective friction~\cite{pushkin2016bugs,mondal2021strong,boffetta2012two} and reported to be a significant factor on emergent active nematic behaviours~\cite{Thijssen2020,Thijssen2020b,Gutierrez2022,Thijssen2021,Ronning2022}.
Confinement-induced effective friction has also been argued to be essential in recent analytic models for reproducing experimental results of swarming bacteria at the leading edge of biofilms~\cite{liu2024emergence}. 
As a result, there has been much interest in the role that friction plays on the flow surrounding swimmers~\cite{Leiderman2016,Nganguia2018,Ho2019,Jeznach2020,Chen2020,Nganguia2020,Daddi-Moussa-Ider2023,Narayanan2024,Liao2024,guzman2025,Almoteri2025,almoteri2025chemotactic,Iqbal2025}. The Brinkman equation, designed for flows subject to homogeneous frictional dissipation, has recently been shown to effectively capture the effect of non-viscous drag due to interfaces on microbial swimming, both in the case of Hele-Shaw cells~\cite{mondal2021strong} and Petri dishes~\cite{fortune2024biophysical}. These two geometries are common in microbial active matter experiments. The effect of Brinkman friction on the diffusive, propulsive, and hydrodynamic behaviour of microbial swimmers has however not been quantitatively described before.

We propose a simple model of swimming that incorporates steric exclusion between cellular bodies, flagellar extent, thermal fluctuations, long-range hydrodynamic interactions and frictional screening due to strong confinement near surfaces onto an effectively 2D space. 
The model, which we call the \textit{Two-length Active Dumbbell diPole} (TADPole) model (\fig{fig:swarm}c), includes flagellar effects as a modulation of the hydrodynamic dipole imposed on the surrounding fluid.

\section{The Two-length Active Dumbbell diPole (TADPole) model}
\label{sctn:TADPole}

The TADPole model consists of a rigid body of length $\ell$ moving within a fluid by applying a constant-magnitude forces to the body in the direction of the swimmer's principle axis $\ehat_s(t)$. 
Since bacterial swimming is force free in viscously overdamping fluids, the force on the body must be balanced by a phantom equal-but-oppoisite force applied to the fluid at a fixed distance from the body along the body axis $\ehat_s(t)$. 
The flagella is included as a phantom particle that applies a force to the fluid at a distance away from the dimer body. 
Employing a force to the fluid a distance away from the body has previously been employed to model force-free bacteria~\cite{Ning2023,furukawa2014activity,deGraaf2016,deGraaf2016b} and active polymers~\cite{sapl2025}. 
However, the TADPole model allows systematic variation of the distance at which this force is applied. 

The size of the TADPole tail is set relative to the body size by applying the phantom force at a distance $\ell d$ from the centre of the body.
The relative size of the tail to the body is $d$, which means that the TADPole model independently varies the range of the steric repulsion created by the body's excluded volume and the dipole moment generated by the flagella for which steric interactions are neglected (\fig{fig:swarm}c). 
This modelling choice reflects the large differences in the hydrodynamic drags due to bacterial bodies and flagella, which are crucial to understanding near-field interactions~\cite{Zhang2021}.

\subsection{Cell body and fluid medium}
\label{sctn:bodyAndFluid}

The following section details how the TADPole model is implemented. 

In the realisation of the TADPole model discussed in this paper, the body consists of a simple dimer (\fig{fig:swarm}).
The dimer is simulated using standard molecular dynamics, and it has a set separation length $\swimmerlength$ (\sctn{sctn:md}). 
In the realisation of the TADPole model implemented here, each bacterial swimmer, labelled $s$, possesses a body modelled as a dimer composed of two monomers attached by a harmonic spring with Weeks-Chandler-Andersen (WCA) purely repulsive interactions between all monomers. 
The dimer defines a body axis $\ehat_s(t)$ point from the back monomer to the head monomer. 
The dynamics of the monomers are modelled by molecular dynamics (MD) with a monomer diameter $\sigma$. 
In this work, the expected body size $\ell$ is set equal to the MD diameter $\sigma$. 
Details are provided in \sctn{sctn:md}. 

The fluid surrounding TADPole swimmers is modelled by multi-particle collision dynamics (MPCD), which is a coarse-grained or mesoscale technique~\cite{slater2009,Winkler2016,Schiller2018,howard2019,Zoettl2020}. 
The MPCD algorithm is a particle-based Navier-Stokes fluid solver that has been well documented as an apt technique to model colloidal physics at the mesoscale~\cite{das2018,howard2019,ruiz2019multi,kozhukhov2025topological,peng2024multiparticle}. 
In this simulation framework, fluid particles have a mass $m$, and they reach thermal equilibrium through a thermostat of energy $\kbt$ at intervals $\delta t$. 
This thermostat is applied to $n$ particles within boxes of side length $a$, including the monomers that constitute the body. 
The specific algorithm used throughout this work is the Andersen-thermostatted MPCD from the open-source NIAMH software~\cite{NIAMH}, which is an algorithm that is amenable to large-scale hydrodynamic simulations~\cite{Westphal2025} and ideal for simulating active matter systems~\cite{Shaebani2020}. 
Details are given in \sctn{sctn:mpcd}. 
The modifications introduced in this work to model Brinkman fluids are explained in a dedicated section (\sctn{sctn:brinkman}).

MD inclusions have been integrated into the MPCD framework from its very conception~\cite{Malevanets2000}. 
MPCD has been employed to study the behaviour of colloidal suspensions~\cite{ripoll2005,Tan2021,Head2024,kozhukhov2025topological}, polymers~\cite{Zoettl2019b,clopes2022,valei2025dynamics}, flows in complex geometries~\cite{Fadda2020,Wamsler2024,Keogh2024}, swimmers in complex fluids~\cite{Zoettl2019,qi2020,mandal2021multiparticle,Mandal2025} and explicit models of flagella~\cite{reigh2013,hu2015,hu2015_scirep,Eisenstecken2016,Mousavi2020,Clopes2021,Ambadipudi2025,martin2025,gui2026}. 
Several models of microswimmers have been implemented in MPCD, including  multi-particle models~\cite{Schwarzendahl2018,Schwarzendahl2019,Schwarzendahl2022}, spherical squirmers~\cite{zoettl2014,zottl2018simulating,goh2023} and elongated squirmers~\cite{Zantop2021,Zantop2022,qi2022,wu-zhang2024}. 
In such cases, the swimmer's excluded volume and hydrodynamic length scales coincide (\fig{fig:swarm}b). 
Thus, the hydrodynamic centre of the flows lies within the excluded volume of the cell body. 
The proposed TADPole model can independently tune these two length scales in a computationally efficient manner (\fig{fig:swarm}c). 

\subsection{Propulsion}
\label{sctn:propulsion}

We now describe how self-propulsion is implemented. 
Micro-swimmers move through viscous liquids that overdamp any forces they apply to the surrounding fluid. 
To move forward, each TADPole must apply an action force $\vec{F}_s^\text{T}$ on the surrounding fluid, which is balanced by an equal-but-opposite propulsive force $\vec{F}_s^\text{P}$ on the TADPole, which itself is overdamped by a drag force $\vec{F}_s^\text{D}$ on the fluid. 
The strength of the propulsive force is constant and the same for all swimmers, 
\begin{align}
    \abs{\vec{F}_s^\text{P}} &= F \ \forall \ s .
\end{align}
The propulsive forces are applied to each MD monomer within the TADPole body, with each monomer subject to a force of magnitude $F/2$ in the direction $\ehat_s(t)$, along the TADPole body axis (\fig{fig:swarm}c). 
Thus, the total propulsive force on TADPole $s$ is $F\ehat_s(t)$. 
The drag force $\vec{F}_s^\text{D}$ is accounted for by including the monomers in the MPCD collision operation, with the monomers treated as MPCD particles of mass $M$ during the collision event (\sctn{sctn:mpcd}). 
In this way, the propulsive force is applied to the fluid and the body is subjected to hydrodynamic resistance, as well as thermal forces. 

The propulsive force must be balanced by the action force. 
The action is modelled as a colinear point force $\vec{F}_s^\text{T} = -F\ehat_s$ and is applied directly to the fluid at the \emph{tail} position 
\begin{align}
    \vec{x}_s^\text{T} &= \vec{x}_s^\text{B} - \dipole\swimmerlength \ehat_s ,
\end{align}
a distance $\dipole\cdot\swimmerlength$ away from the back monomer at position $\vec{x}_s^\text{B}$ (\fig{fig:swarm}c). 
Similar approaches for a fixed distance have been used to ensure force-free active systems~\cite{Ning2023,furukawa2014activity,deGraaf2016,sapl2025}
The coefficient $\dipole$ sets the length of the flagella relative to the body length $\swimmerlength$. 
It controls the hydrodynamic dipole strength for a given propulsive force $F$ and allows the TADPole model to account for flagellar lengths that are larger than the body size, where the  dipole centre lies outside of the excluded volume of the body, in contrast to particle models where the body and hydrodynamical length are comparable, such that the dipole centre cannot lie outside the body.

The action force is applied directly to the MPCD fluid by including it as a force in the MPCD collision step (\sctn{sctn:mpcd}; \eq{eq:collision}).
While $\vec{x}_s^\text{T}$ is off-grid, the force itself is spread to all MPCD particles locally within cell $C$, as 
\begin{align}
    \vec{f}_i &= -\frac{F}{N_C}\delta_C\left(\vec{x}_s^\text{T}\right) \ehat_s  ,    
\end{align}
where $\delta_C\left(\vec{x}_s^\text{T}\right)=1$ if $\vec{x}_s^\text{T}$ is within cell $C$ and $0$ otherwise, and $N_C$ is the number of particles in cell $C$. 

In this TADPole implementation, the swimmers do not perform run-tumble~\cite{Wu-Zhang2025}, run-reversal~\cite{son2013,Guseva2025}, or other temporally varying propulsion strategy. 
The TADPole model could be extended to account for such motility dynamics, but here we introduce the base model. 

\begin{figure*}[tb]
    \centering
    \includegraphics[width=0.9\textwidth]{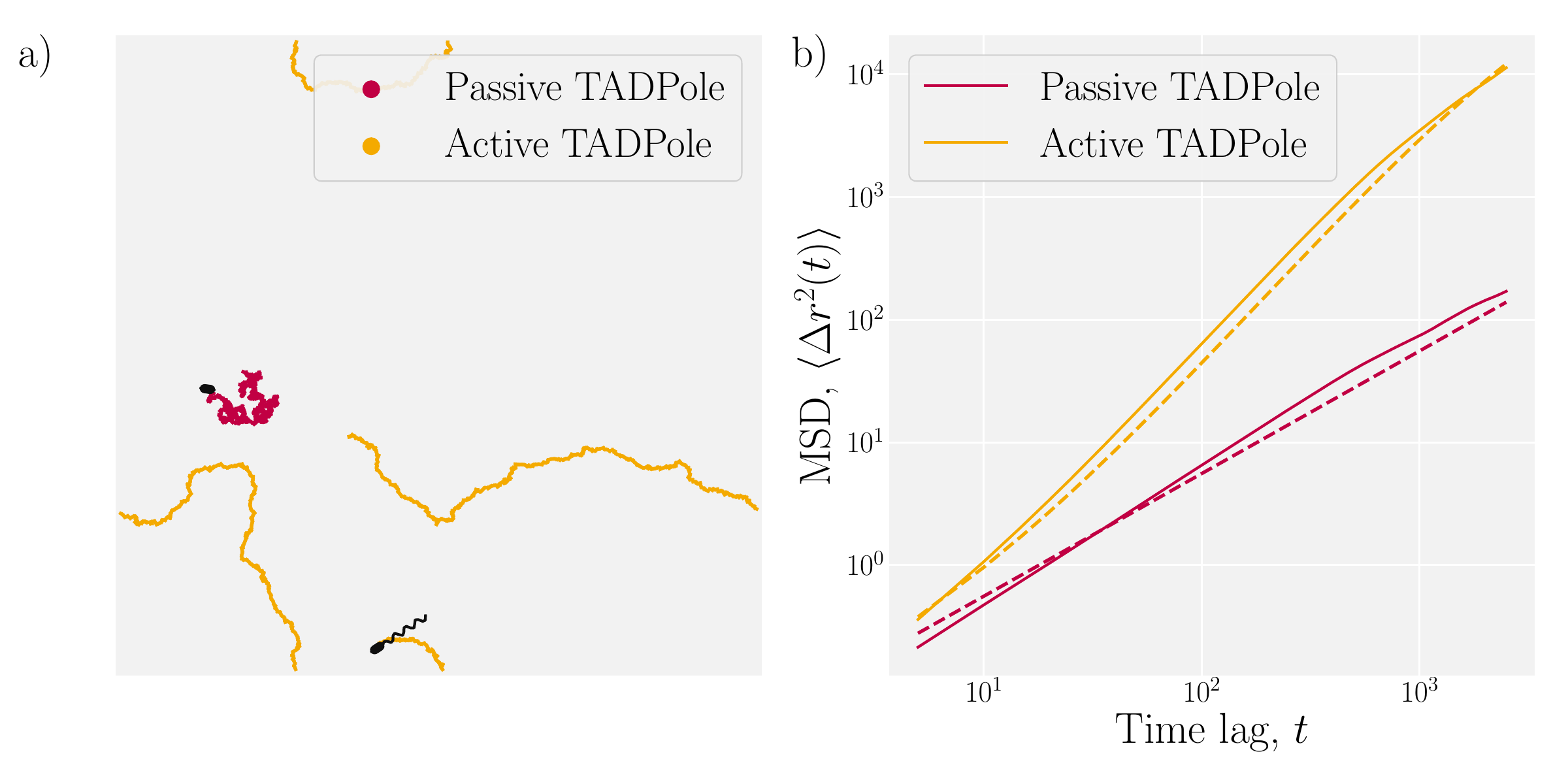}
    \caption{{\bf Trajectories of a non-motile (red) and self-propelled (yellow) TADPole, with their corresponding Mean Squared Displacement.} 
    {\bf (a)} Overlayed trajectories of two TADPoles of size $\swimmerlength=4$ in a box of size $L^2=200\times200$. 
    Red track corresponds to a TADPole trajectory without propulsion force, while yellow corresponds to one with a propulsion force $F=5$. 
    {\bf (b)} Self-propelled and non-motile mean-squared displacement (MSD) as a function of time lag $t$, computed from the same simulation as the tracks shown in a). 
    The fits (dashed lines) correspond to $\av{ \Delta r^2(t) } = 2\dim\transdiff t$ for the non-motile TADPole and \eq{eq:motileMSD} for the self-propelled one.}
    \label{fig:MSDdecomp}
\end{figure*}

\subsection{Simulation Parameters}
\label{sctn:parameter}

Units are set by the natural MPCD simulation parameters. 
Lengths are measured in units of the collision cell lattice spacing $a=1$; mass in units of MPCD fluid particle mass $m_i=m=1 \ \forall \ i$; and the energy scale is given by the thermostat $\kbt=1$. 
The units of time are $a\sqrt{m/\kbt}=1$ and the timestep is set to $\timestep=0.1$. 
Simulations are run in both $\dim=2$ and $\dim=3$ dimensions. 
The mean number of particles per cell $\av{N_C}=20$ is equivalent to both the number density $n=\av{N_C}/a^\dim=20$ and mass density $nm=20$ of the fluid in simulation units. 
The viscosity $\visc$ of the MPCD fluid is set by the timestep and density~\cite{noguchi2008transport}. 
For the parameters used here, $\visc=17.7$. 

Each monomer within the TADPole dimers is assigned the same mass as the fluid in an MPCD cell, $M=nm$. 
The strength of the WCA potential is $\epsilon=1$ and the harmonic spring constant dimerising the bacterial body is $k=30$. 
The size of the dimer $\swimmerlength=\sigma$ is varied within $\swimmerlength\in[1,12]$. 
The dipole coefficient is varied between $\dipole\in[1,8]$, such that the dipolar length scale $\swimmerlength \ \left(\dipole+1/2\right)$ varies in the range $[1.5,34]$. 
Propulsive forces in the range $F\in[0,160]$ are considered.

The system size $L$ is varied. 
The simulations are typically performed without a warmup time as the overdamped dynamics studied here are not observed to vary as a function of time, unless otherwise stated, and the data is collected for a minimum of $10^4$ MPCD time units. 
Periodic boundary conditions are used throughout, except for channel flow in \sctn{sctn:brinkman}, where impermeable, no-slip walls are implemented via bounce-back boundary conditions with virtual particles~\cite{Lamura2001}. 

\section{Single swimmer dynamics}
\label{sctn:single}

The two lengths of the TADPole model aim to reproduce the lengths of a bacterial body $\swimmerlength$ and the centre of the dipole caused by the flagellar bundle $\swimmerlength(\dipole+1/2)$. 
This section demonstrates how the TADPole swimmer mimics bacterial motion. 
We verify that the diffusive behaviour of a single monomer as a function of monomer mass $M$ behaves as expected in \sctn{sctn:PointDiff} to give context to the non-motile properties of the TADPole model. 
The swimmer length $\swimmerlength$ controls the steric repulsion between TADPoles, and sets a rotational timescale (\sctn{sctn:passive}). 
In \sctn{sctn:swimming}, the role of the swimming propulsion force $F$ in the TADPole model is discussed.
The length scale set by the dipolar coefficient, $\swimmerlength(\dipole+1/2)$, is linked to the hydrodynamic flows that are induced in the surrounding fluid by the TADPole swimmer (\sctn{sctn:flow}). 

\subsection{Non-motile properties of the TADPole model}
\label{sctn:passive}

When the propulsion force is set to zero ($F=0$), the TADPole is simply a non-motile dimer of length $\swimmerlength$ diffusing in a thermalized fluid (\fig{fig:MSDdecomp}a). 
To measure the thermal diffusion of the TADPole, the length is varied across $\swimmerlength\in[1,20]$. 
For each parameter, fifteen repeats are averaged. 
The translational diffusion coefficients $\transdiff$ are computed from the MSDs $\av{ \Delta r^2(t) }$ (\fig{fig:MSDdecomp}b). 
Likewise, the rotational diffusion $\rotdiff$ is found from the mean-squared angular displacements (MSAD) $\av{ \Delta \theta^2(t) } = 2(\dim-1)\rotdiff t$, where $\Delta \theta = \cos^{-1}\left(\ehat_s(t_0)\cdot\ehat_s(t_0+t)\right)$. 
Fitting the MSD and MSAD allows the translational and rotational diffusion coefficients to be computed. 

\begin{figure}[tb]
    \centering
    \includegraphics[width=0.49\textwidth]{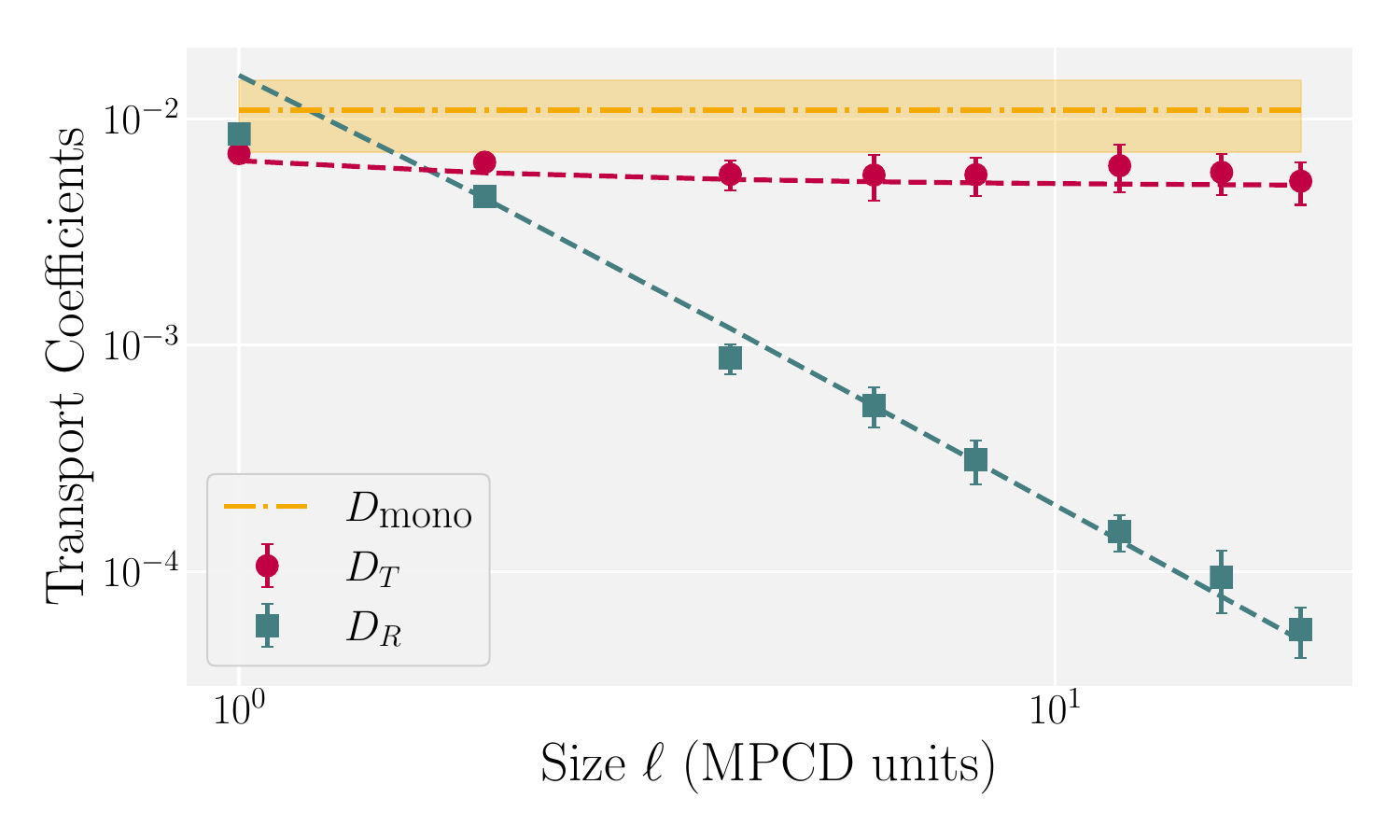}
    \caption{{\bf Transport coefficients of a non-motile TADPole in a 3D fluid.} 
    The translational diffusion coefficient $\transdiff$ (crimson curve) is constant with body size $\ell$, with a value slightly smaller than the translational diffusion coefficient of a single monomer (amber curve). 
    The rotational diffusion coefficient $\rotdiff$ decreases as the TADPole length increase, following a power law of $-2$ (teal dotted line).
    }
    \label{fig:3Dsize}
\end{figure}

The fits capture the averaged trajectories well (\fig{fig:MSDdecomp}b). 
The resulting $\transdiff$ and $\rotdiff$ diffusion coefficients are plotted on a single graph (\fig{fig:3Dsize}). 
This is for dimensionality $\dim=3$, and $\dim=2$ is shown in \sctn{sctn:2D-diff}. 
The value of the translational diffusion coefficient is seen to be independent of the monomer separation.
Averaging over every TADPole size gives 
\begin{equation}
    \transdiff=\left(\ 5.9\pm0.6\ \right) \times 10^{-3},
    \label{eq:transdiff3d}
\end{equation}
which is lower than the diffusion coefficient of a solitary monomer of the same mass (\fig{fig:3Dsize}; dash-dot yellow curve). 
If the monomers did not hydrodynamically interact with each other, one would expect $\transdiff = D_\textrm{mono} / 2$~\cite{heinsalu2008dimer}, where $D_\textrm{mono}$ is the $M\gg m$ limit of the single monomer diffusion (\sctn{sctn:PointDiff}). 
The hydrodynamic coupling of the monomers can be described by considering the mobility of a sphere of hydrodynamic radius $\ah$,
\begin{equation}
    \mob^\circ_0=(6\pi\,\visc\,\ah)^{-1}.
\end{equation}
The value $\ah$ translates the effective radius of the point-like monomers when they undergo fluid-mediated interactions, with the monomers interpreted as having perfect slip boundary conditions. Using the diffusion coefficient of a monomer in the same conditions (\sctn{sctn:PointDiff}), the hydrodynamic radius is found to be $\ah=\frac{\kbt}{6\pi\visc D_0}=0.27\pm0.03$. The motion of a dimer of length $\swimmerlength$ along its axis and perpendicularly to it is then, respectively, mediated by \begin{equation}
    \mob^\circ_\parallel(\swimmerlength)=(4\pi\,\visc\,\swimmerlength)^{-1}
\end{equation}
and \begin{equation}
    \mob^\circ_\perp(\swimmerlength)=(8\pi\,\visc\,\swimmerlength)^{-1},
\end{equation}
through the Oseen tensor~\cite{happel2012low}. The translational diffusion coefficient is then given by \begin{equation}
    \transdiff=\frac{\kbt}{2}\left(\mob^\circ_0+\frac{\mob^\circ_\parallel+2\mob^\circ_\perp}{3}\right).
\end{equation}
For $\ell\gg\ah$, this value is dominated by the contribution of half the mobility of a monomer, as expected.  This prediction agrees well with the data (\fig{fig:3Dsize}, red data points and dotted line).
The rotational diffusion coefficient is expected to follow \begin{equation}
    \rotdiff=\frac{2\kbt}{\swimmerlength^2}\left(\mob^\circ_0-\mob^\circ_\perp\right).
\end{equation}
This equation is in agreement with the simulation data (\fig{fig:3Dsize} blue dashed line).

The translational diffusion does not depend on TADPole length, which may be initially surprising if one expects the translational diffusion coefficient to depend on length through the Stokes-Einstein equation (\sctn{sctn:PointDiff}; \eq{eq:stokesEinstein})~\cite{kim2005,happel2012low}. 
However, in the TADPole model, the translational diffusion coefficient $\transdiff$ does not depend strongly on the dimer size $\ell$ because the TADPole dimer only interacts with the surrounding MPCD fluids at two points: the head and back monomer positions. 
Therefore, the hydrodynamic drag experienced by the TADPole model is not comparable to the hydrodynamic drag of a smooth, continuous rod of length $\ell$. 
Instead, $\transdiff$ for the TADPole model results from the drag experienced by two heavy point-like particles, with variation in $\transdiff$ due only to changes in the hydrodynamic coupling between the head and tail monomers. 
As the body elongates, the number of monomers does not increase and so the diffusion constant does not vary substantially.

On the other hand, the increased distance between the head/back monomers does have a substantial effect on the thermal rotations experienced by the TADPole dimer. 
A longer TADPole experiences less rotational diffusion than a short one, with the functional relationship~\cite{zottl2016}
\begin{align}
    \rotdiff &\sim \frac{\transdiff}{\ell^2}
    \label{eq:rotDiff}
\end{align}
confirmed to hold in simulations (\fig{fig:3Dsize}, teal dashed line). 
The same scaling is found in 2D (\sctn{sctn:2D-diff}).

This rotational diffusion is essential to the swimming dynamics since it directly controls the persistence time of the swimming direction $\ehat_s$. 
The rotational diffusivity dictates the decorrelation time scale $\tau_\textrm{R} \equiv 1 / \rotdiff$. 
Since modifying $\ell$ modifies $\rotdiff$ but not $\transdiff$, we can modulate the ratio between diffusive time scale and decorrelation time scale by varying the TADPole length. 

\begin{figure}[tb]
    \centering
    \includegraphics[width=0.5\textwidth]{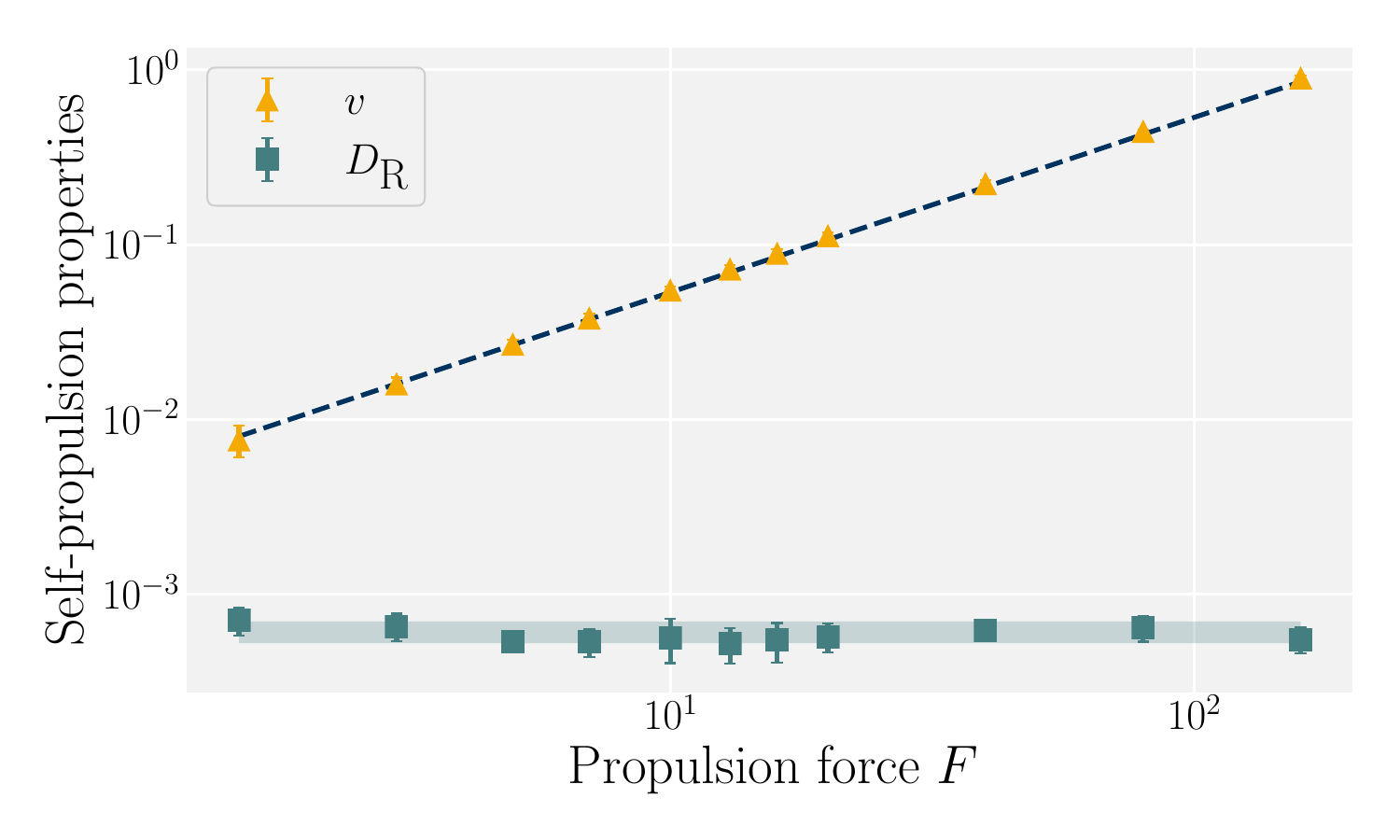}
    \caption{
    {\bf Kinetic properties of self-propelled dumbbell swimmers as functions of propulsion force.} 
    The swimming speed $v$ for a swimmer of length $\ell=4$ is shown to increase linearly with the swimming force $F$, whilst the rotational diffusion coefficient $\rotdiff$ does not vary. The shaded blue area denotes the rotational diffusion of a passive TADPole along with its measured variability. The dashed black line denotes a prediction based on the TADPole's force implementation.
    }
    \label{fig:ActProp}
\end{figure}

\subsection{TADPole swimming}
\label{sctn:swimming}

When the propulsion force $F$  is non-zero, the TADPole becomes a self-propelled particle (\fig{fig:MSDdecomp}a). 
The resulting MSD $\av{ \Delta r^2(t) }$ of this self-propelled particle is much greater than its passive case (\fig{fig:MSDdecomp}b). 
While the non-motile trajectory is purely diffusive, the propulsive force along the axis of the TADPole swimmer causes it to have persistent motion for times comparable to $1 / \rotdiff$. 
The MSD for a particle with thermal diffusivity $\transdiff$ with self-propulsion speed $v$ is~\cite{zottl2016}
\begin{align}
    \av{ \Delta r^2(t) } &= 2\dim\transdiff t-2v^2\frac{1-e^{-t(\dim-1)\rotdiff}}{(\dim-1)^2\rotdiff^2}+\frac{2v^2}{(\dim-1)\rotdiff}t .
    \label{eq:motileMSD}
\end{align}
The first term represents thermal translational diffusion measured in \sctn{sctn:passive}, the second term controls the intermediate propulsion and the last term is the effective diffusion contribution due to rotational decorrelation of the self-propelled motion via $\rotdiff$. 
The MSAD is constant with $F$ since the force does not significantly affect dimer length (\fig{fig:DumbbellSep}b) and so the value of $\rotdiff = (5.9\pm0.6)\times10^{-4}$ for $\ell=4$ does not change with $F$ (\fig{fig:ActProp} blue data). 

Since each factor in \eq{eq:motileMSD} has been measured except swimming speed $v$ by fitting to the non-motile MSDs (\sctn{sctn:passive}), the motile MSD can be fitted with $v$ as the single remaining free-parameter as done in  \fig{fig:MSDdecomp}b. 
Solitary TADPole swimmers in a $60\times60\times60$ system with periodic boundary conditions exhibit a linear relationship between propulsive force and swimming speed (\fig{fig:ActProp}). 
This relationship is \begin{equation}
    v=\frac{F}{2}\Big(\mob^\circ_0+\mob^\circ_\parallel(\swimmerlength)-\mob^\circ_\parallel(\dipole\,\swimmerlength)-\mob^\circ_\parallel((\dipole+1)\,\swimmerlength)\Big)
\end{equation} where the first two terms contain the mobility of the dimer and the following two any backflow due to the force implementation (\fig{fig:ActProp} black dashed line).

To compare the TADPole model with experimentally relevant bacteria, consider the Péclet number $\Pe$ of the TADPole swimmers. The Péclet number is defined as $\Pe = v\swimmerlength / \transdiff$, and it quantifies the ratio of diffusive and propulsive time scales. 
It typically is of order $\order{1}-\order{100}$ for run-and-tumbling planktonic bacteria~\cite{ganesh2023numerical}. 
In the TADPole model, $\Pe$ can be tuned with propulsion force $F$ and body length $\swimmerlength$. 
An intermediate propulsion force $F=5$ and body length $\swimmerlength=4$ corresponds to a Péclet number of order $\order{10}$. 
Thus, the TADPole model without tumbling can effectively simulate tumbling bacteria. 
Similarly, the Reynolds number $\Rey$, quantifying the ratio of inertial to viscous effects, is reasonable in the TADPole model. 
Reynolds number is typically of order $\order{10^{-4}-10^{-5}}$ in bacteria~\cite{lauga2009hydrodynamics}. 
For the TADPole model, $\Rey$ is of order $\order{10^{-1}}$, which is higher than for real bacteria but sufficiently small that assuming the viscosity-dominated Stokes limit is adequate. 
While $\Rey$ could be tuned by lowering the propulsion force, this would subsequently lower the Péclet number. 
For the remainder of this work, we will use $\swimmerlength=4$ and $F=5$, unless specified otherwise, which have $\Pe=20$ and $\Rey=0.1$. 

\begin{figure}[tb]
    \centering
    \includegraphics[width=0.5\textwidth]{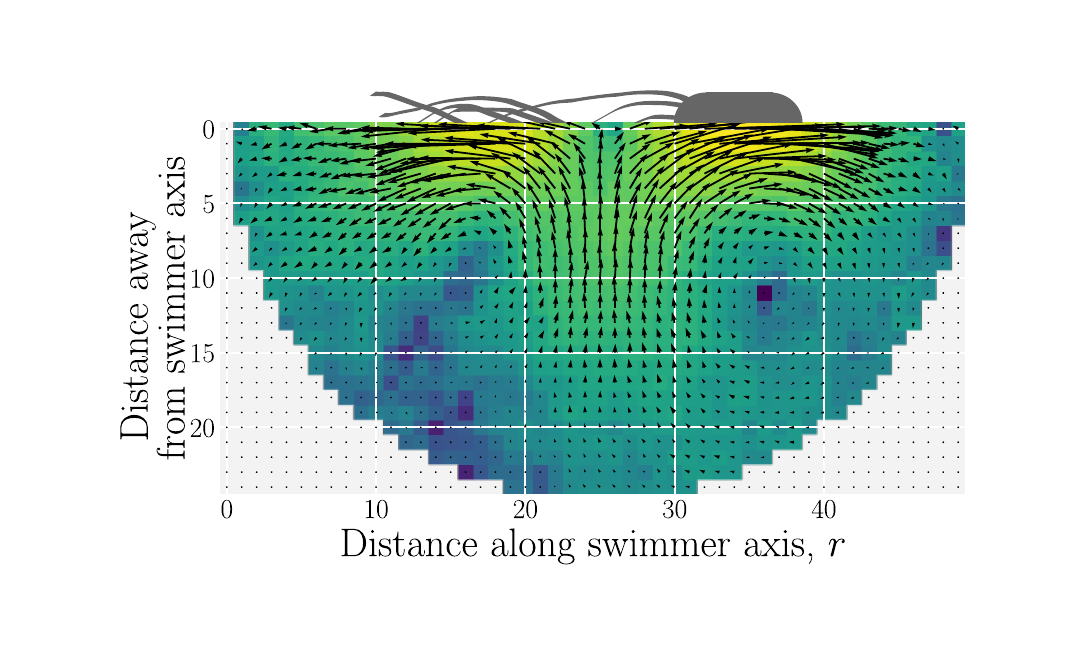}
    \caption{
    {\bf Azimuthally-averaged flow of MPCD particles around a TADPole of body.}  TADPole length $\swimmerlength=4$, dipole parameter $\dipole=4$, and propulsion force $F=5$, in a box of $50\times50\times50$ MPCD cells with periodic boundary conditions.
    The hydrodynamic length scale is $\swimmerlength(\dipole+1/2)=18$. 
    This flow field has been interpolated on a finer grid than the MPCD lattice (\sctn{sctn:decompDiscrete}). 
    }
    \label{fig:ADSFlowProf}
\end{figure}

\subsection{Flow induced by single TADPoles}
\label{sctn:flow}

\begin{figure}[tb]
    \centering
    \includegraphics[width=0.5\textwidth]{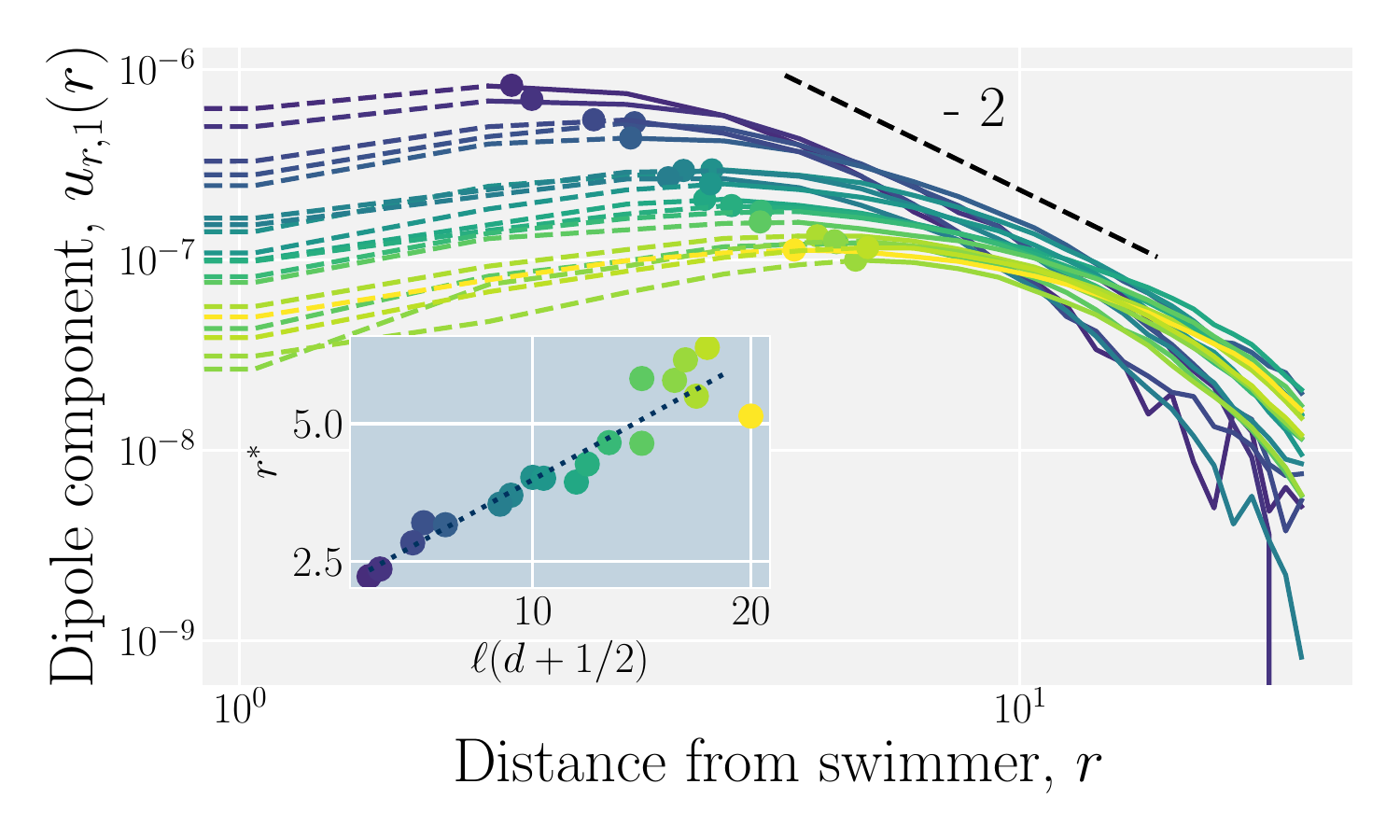}
    \caption{
    {\bf Dipolar component of flow $u_{1,r}(r)$ as a function of distance from the swimmer $r$ due to swimmers of different sizes.} 
    Each curve corresponds to a different pair of parameters  for the swimmer body length and dipole parameter. 
    The maximum is marked by a circle, with shorter distances highlighted with dashed lines and longer distances with solid lines. 
    {\bf Inset:} The distance $\hydrad$ where the dipolar moment is maximal is plotted as a function of the hydrodynamic length scale, $\swimmerlength(\dipole+1/2)$, obtained in equation \eq{eq:dipolar}
    The dashed line corresponds to a linear fit, with a slope of $1/F$ as expected from \eq{eq:dipolar}, and an intercept of $2$. 
    }
    \label{fig:flowcollapse}
\end{figure}

As bacteria move, they generate flows in the surrounding fluid. 
Given that thrust and drag forces on the fluid are equal-but-opposite, a dipolar profile emerges as the primary component of the flow surrounding a single swimming bacterium~\cite{lauga2016bacterial,drescher2011fluid}. 
This section verifies the flow profile around a solitary TADPole, first qualitatively (\fig{fig:ADSFlowProf}) then quantitatively (\fig{fig:flowcollapse})
In this section, simulations are performed in a 3D box of size $L^3 = 50\times50\times50$ with periodic boundary conditions.
The velocity field is obtained through an azimuthal and temporal average in the TADPole's reference frame over 15 repeats. 

The average flow profile in the reference frame of the swimming TADPole exhibits the characteristic profile of a dipole (\fig{fig:ADSFlowProf}). However, unlike typical models, the centre of the dipole $\swimmerlength(\dipole+1/2)$ can be tuned independently and even be placed outside of the excluded volume of the swimmer body. 
The drag and self-propulsion force generate colinear-but-opposite flows in front and behind the TADPole swimmer. 
The pressure maintains a constant density by sucking fluid in from the directions perpendicular to the body axis, resulting in a characteristic cross shaped dipolar flow~\cite{kim2005}. 
In any closed system, the total amount of fluid is constrained, which leads to recirculation loops that perturb the ideal cross shape into a "clover" (\fig{fig:ADSFlowProf}). 

To strengthen these qualitative observations, the analytical flow field $\vec{u}(\vec{r})$ can be predicted for the TADPoles in an infinite system and Stokes limit by summing Stokeslets, which represent the response of the surrounding fluid to a point-like force. 
An overview of the approach can be found in \sctn{sctn:greens}~\cite{deGraaf2016}.  
Crucially, the flow profile prediction comes from the addition of a Stokeslet at each point where a point force is applied to the fluid in the TADPole model, \ie\ at the tail, and at both the head and back monomers of the body (\fig{fig:swarm}; \sctn{appendix:flow}). 
Since Stokeslets decay in space, this prediction is approximated by directional Taylor expansion, resulting to first order in
\begin{align}
    \vec{u}(\vec{r}) 
    &= \swimmerlength F\left(\dipole+\frac{1}{2}\right) \vec{u}_1(\vec{r})+\order{\swimmerlength^2} ,
    \label{eq:dipolar}
\end{align}
where $\vec{u}_1(\vec{r})$ represents symmetric dipolar flow, which decays as $\vec{u}_1(\vec{r}) \sim r^{-2}$ in 3D (\sctn{sctn:greens}), and $\swimmerlength F\left(\dipole+\frac{1}{2}\right)$ represents the dipolar strength. 
\EQ{eq:dipolar} can be used to extract the dominant radial contribution to the flow field $u_{1,r}(r)$ using orthogonality (\sctn{appendix:flow}). 
A more accurate description of the theoretical flow field would include terms corresponding to recirculation loops due to the finite size of the system, which  can be obtained using Ewald summation to account for the periodic boundary conditions~\cite{ishikawa2021rheology} or regularized Stokeslets~\cite{zhao2019method}. 
However, we will show that neither of those methods are necessary to quantify the typical size of the induced dipoles. 

The dipole flow $u_{1,r}(r)$ for various relative flagella lengths $\dipole$ are shown in \fig{fig:flowcollapse}. 
In the far-field limit of $r\gg\swimmerlength\left(\dipole+1/2\right)$ (solid lines), the magnitude of the dipolar component of the flow  continuously decreases, following an inverse-square power law, as expected for dipolar flows in 3D (\sctn{appendix:HOT}). 
Since $u_{1,r}(r)$ represents the shape of the dipole flow, independent of the dipolar strength $\swimmerlength F\left(\dipole+1/2\right)$, the curves are expected to collapse in the far-field limit. 
The data reproduces this far-field expectation, with deviations likely due to differences in the size of the TADPoles relative to system size. 

At distances closer to the TADPole, near-field effects become clear (\fig{fig:flowcollapse}; dotted lines). 
In this near-field region, $u_{1,r}(r)$ increases to a maximum value which occurs at a distance $\hydrad$.
The position of the maximum $\hydrad$ represents the hydrodynamics size of the TADPole and it grows linearly with the dipole strength $\dipole$ (\fig{fig:flowcollapse}; inset). 
A linear fit
\begin{align}
    \hydrad = c_1 \swimmerlength \left(\dipole+1/2\right) + c_2 
    \label{eq:predDip}
\end{align}
is found to work well (\fig{fig:flowcollapse}; inset), where the fitting parameter $c_2=1.7\pm0.2$ represents the smallest dipolar flow quantifiable in this framework and $c_1=0.23\pm0.01$ quantifies the dependency of the dipolar flow size on the full size of the TADPole object.
Thus, the TADPole model produces dipolar flow with a characteristic hydrodynamic size which can be tuned by modifying either the TADPole body length $\swimmerlength$ or the dipole parameter $\dipole$. 

The results presented for the flow profile in \fig{fig:flowcollapse} are for a 3D system but \eq{eq:dipolar} holds in both two and three dimensions --- though the expression of the dipolar flow field $\vec{u}_1(\vec{r})$ differs for each. 
In 3D, the dipolar flow field is described by a Legendre polynomial, with a radial dependence of $r^{-2}$ (\sctn{appendix:HOT}). 
In 2D, its shape is described by a Chebyshev polynomial, and its radial dependance goes as $r^{-1}$ (\sctn{appendix:HOT}). 
This slower decay amplifies finite-size effects, as is expected for hydrodynamics in 2D~\cite{punkkinen2005dynamics} and, while a similar analysis could be applied to two-dimensional simulations, the slow decay of the Stokeslets increases finite-size effects, rending the dipolar component challenging to resolve. 
Furthermore, bacterial swimming often occurs in thin quasi-2D liquid films that are confined to the immediate vicinity of no-slip surfaces which act as momentum sinks. 
The next section will describe the effect of confinement-induced effective friction on the motion of individual TADPoles.

\section{Confinement-induced effective friction in 2D MPCD simulations}
\label{sctn:friction}

When confined to the vicinity of submersed surfaces, swimming bacteria are restricted to quasi-two dimensional environments~\cite{hu2015_scirep,Eisenstecken2016,qi2017,Mousavi2020,Fadda2020,Zantop2021,Zantop2022,martin2025}. 
In this situation, momentum dissipation due to the no-slip condition suppresses flows and long-ranged hydrodynamic interactions decay faster. 
On scales greater than the confinement length scale, the momentum sink due to drag at the walls acts as an effective homogeneous friction. 
Rather than modelling the full $\dim=3$ dimensional flows, we propose that MPCD simulations can be run in 2D, with an additional friction term representing the sink of momentum due to a nearby no-slip surface at all points~\cite{Jeanneret2019}. 
While this approach is not expected to accurately model short-range interactions between swimmers that are closer than the confinement length scale, it is expected to be a suitable model when the confinement is strong. 

\begin{figure}[tb]
    \centering
    \includegraphics[width=0.49\textwidth]{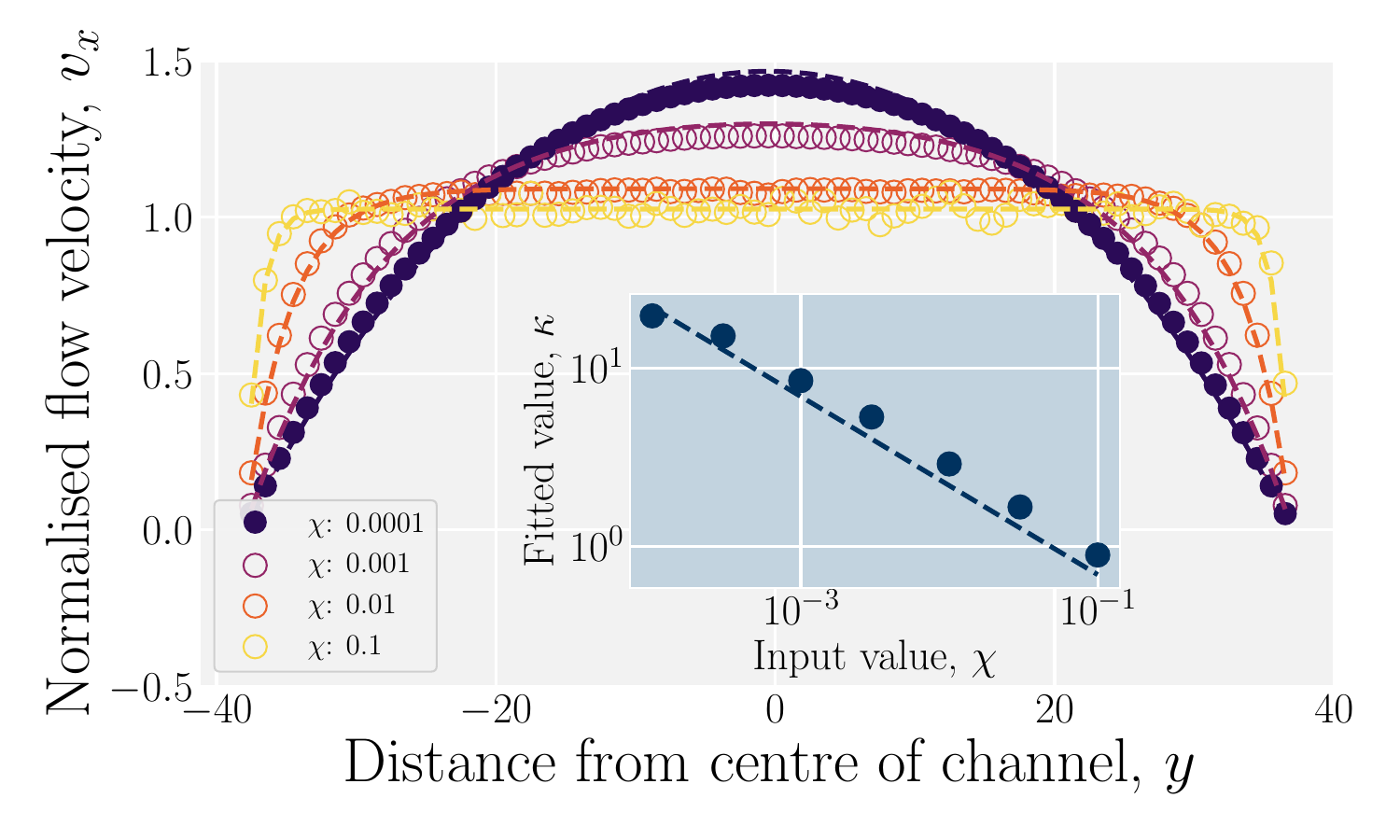}
    \caption{{\bf Averaged flow profile through a 2D channel of size $150\times 75$ comprising of no-slip walls and periodic longitudinal boundary conditions.} 
    Flow velocity $v_x$ in the longitudinal direction, with the flow in the lateral direction $y$ zero by symmetry. 
    Markers are filled when the friction length scale $\brink$ is smaller than the pipe radius, and empty otherwise. 
    {\bf Inset:} Comparison of the value of $\brink$, obtained through fitting \eq{eq:ChannelFit}, with the  input value $\fric$.
    }
    \label{fig:pipeflow}
\end{figure}

The MPCD algorithm models a thermalised fluid by performing coarse-grained multi-particle collisions, which equilibrate fluid particles following a set thermostat (\sctn{sctn:mpcd}). 
We propose that confinement-induced effective friction can be accounted for in MPCD by the addition of a parameter $\fric$ in the collision operator for the velocity $\vec{v}_i$ of the $i$\textsuperscript{th} fluid particle. 
If friction acts on the fluid, the velocity update rule becomes 
\begin{align}
    \vec{v}_i(t+\timestep) &= \left(1-\fric\right)\vec{v}_{\textrm{C}}(t)+\vec{v}_i^{\textrm{rand}}(t)-\av{\vec{v}_j^{\textrm{rand}}(t)}_{C}+\timestep\frac{\vec{f}_i}{m_i}, 
    \label{eq:fricCollision}
\end{align}
where the friction coefficient $\chi$ is dimensionless and $\vec{v}_{\textrm{C}}(t) = \av{\vec{v}(t)}_{\textrm{C}}$ is the velocity of MPCD cell $C$ within which particle $i$ resides, $\vec{v}_i^{\textrm{rand}}(t)$ is a Andersen themostatted random velocity~\cite{noguchi2007particle,Gompper2009} and $\vec{f}_i$ is the external force, which is zero unless a phantom tail of a TADPole resides in cell $C$. 
This is equivalent to the traditional Andersen-thermostatted MPCD, except that the factor $(1-\fric)$ reduces the local average velocity. 

The MPCD friction parameter $\fric$ in \eq{eq:fricCollision} will be shown to act as a momentum sink at the microscopic level. 
It acts on each fluid particle in each cell during each collision event. 
The loss on each particle is proportional to the centre of mass velocity of the MPCD cell. 
From \eq{eq:fricCollision}, the friction parameter should only take values in the range $0\leq\fric\leq1$, as any value outside of this range would locally inject momentum instead of dissipating it~\cite{Pandit2025}. 
Setting $\fric=1$ turns MPCD into a Brownian dynamics simulator, with hydrodynamics fully suppressed. 

At the macroscopic level, the friction can be postulated to turn the Stokes equation (\sctn{sctn:stokesdecomp}) into the Brinkman equation~\cite{brinkman1949calculation,thampi2014active,Ronning2022,Thijssen2020}
\begin{align}
    \visc\left(\laplace-\brink^{-2}\right)\textbf{v}-\grad p &= \textbf{F} , 
    \label{eq:brink}
\end{align}
where $\visc$, $p$, and $\textbf{v}$ are the fluid viscosity, pressure, and velocity field. 
On the right-hand side, $\textbf{F}$ represents any external forces. 
Most relevantly, $\brink$ is the Brinkman length scale, which quantifies the distance over which hydrodynamics are screened by frictional drag. 

We will show that the addition of the coefficient $\fric$ amounts to simulating the Navier-Stokes with an external friction force~\cite{brinkman1949calculation}, which can mimic energy dissipation due to strong confinement by immersed surfaces, allowing for effective simulation of quasi-2D systems~\cite{chen2017}. 
In the next section, we will show that setting $\fric$ to a large value removes any memory from the system, destroying coherent flows and making the system "dry"~\cite{marchetti2013}. 

\subsection{The MPCD friction parameter and the Brinkman length}
\label{sctn:brinkman}

We consider macroscopically driven flows with the proposed frictional MPCD algorithm without TADPoles before considering flows around screened TADPole swimmers. 
Simulations of MPCD fluid flowing down a channel subject to varying friction coefficients $\fric\in [0,0.1]$ in a $75\times150$ system are driven by an externally imposed acceleration $\vec{g}=0.02\hat{\vec{x}}$, which is equivalent to a pressure gradient $G\hat{\vec{x}}=\rho \vec{g}$, with no-slip boundary conditions at the top and bottom walls and periodic boundary conditions along the long axis. 
This 2D geometry with friction models a thin-gap channel in which the length and width are modelled explicitly, but the height is accounted for through $\fric$. 
The flows in each case are averaged longitudinally and temporally (\fig{fig:pipeflow}).

The flow profiles expected by solving \eq{eq:brink} in a 2D planar channel subject to friction and also no-slip boundary conditions are of the form
\begin{align}
    \vec{v}(y) &= \frac{G\brink^2}{\visc}\ \left(1-\frac{\cosh( y/\brink)}{\cosh(L/\brink)}\right) \hat{\vec{x}}  
    \label{eq:ChannelFit}
\end{align}
where $L$ is the pipe's half-width.
Fitting \eq{eq:ChannelFit} to the measured flow profiles with $\brink$ as a free parameter, we observe excellent agreement with the data (\fig{fig:pipeflow}). 
The flow transitions from parabolic Poiseuille flow when $\fric\to0$ to plug-like flow as $\fric\to0.1$ (\fig{fig:pipeflow}). 

Furthermore, the fitted Brinkman length $\brink$ varies monotonically with $\fric$ (\fig{fig:pipeflow}; inset). 
We postulate the relationship between the macroscopic $\brink$ and the algorithmic $\fric$ to be 
\begin{equation}
    \brink = a \sqrt{\frac{\Const}{\fric}} ,
    \label{eq:brinkcoeff}
\end{equation} 
where $a$ is the size of an MPCD cell, setting the unit of length in our simulations and $\Const$ is a constant. This relationship provides a physical interpretation for the friction parameter $\fric$ and follows the numerical data well with a value of $\Const=(\ 8.8\pm0.1\ )\times10^{-2}$(\fig{fig:pipeflow}, inset).

In an Andersen-thermostatted MPCD simulation, viscosity depends on the collision timestep $\delta t$~\cite{ripoll2005}. Consequently, the constant $\Const$ could be expected to exhibit a timestep dependency. In our simulation framework, the value of $\Const$ exhibited only minor fluctuations over variations of two decades in the timestep $\delta t$.  In all the simulations presented here, $\delta t=0.1$.
The next sections describe the effect that this new form of dissipation has on the properties of the TADPole.

\begin{figure}[tb]
    \centering
    \includegraphics[width=0.49\textwidth]{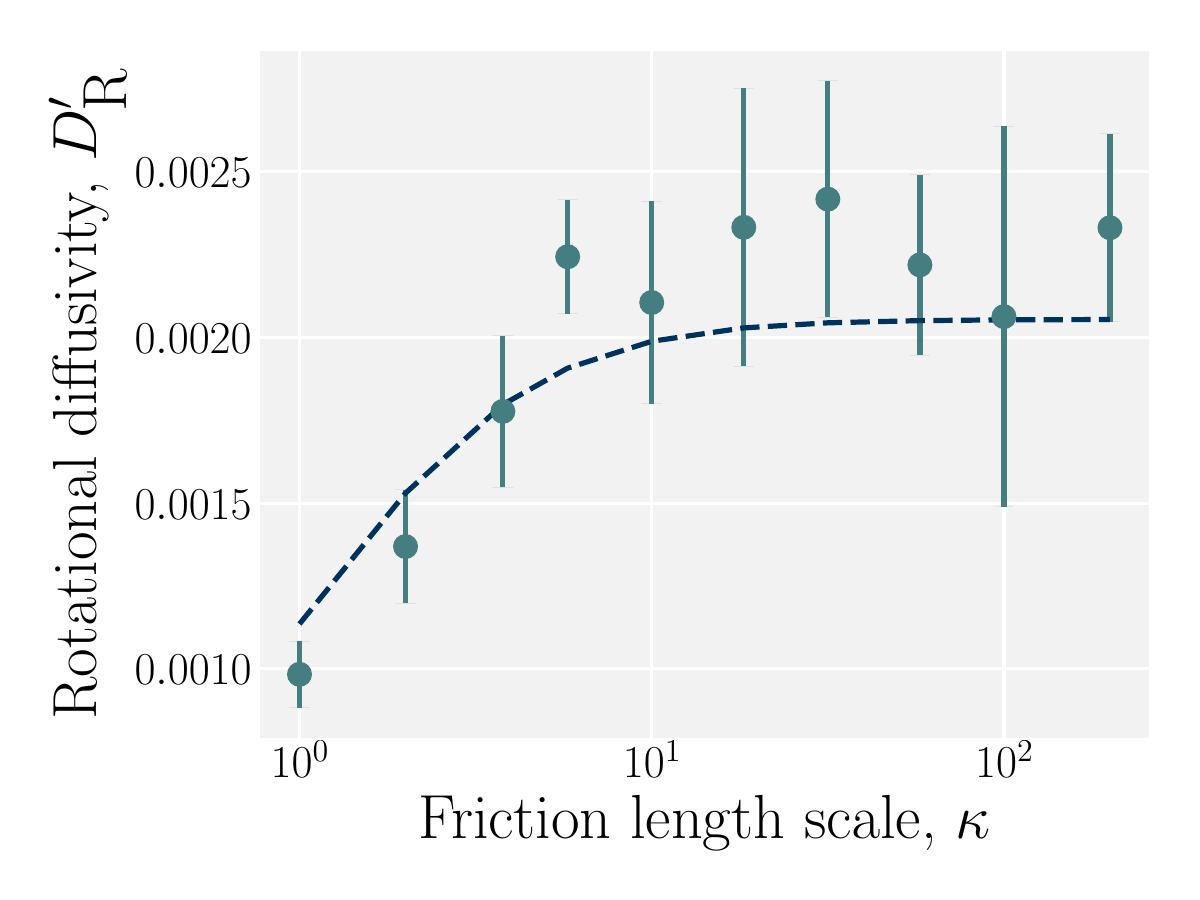}
    \caption{{\bf Influence of the friction length scale $\brink$ on the rotational diffusion coefficient $\rotdiff'$ of a TADPole of size $\swimmerlength=4$.} 
    The theoretical curve (dashed curve) is a fit to \eq{eq:DR} with hydrodynamic radius $\ah=(1.9\pm0.2)\times10^{-1}$. 
    }
    \label{fig:fricRPass}
\end{figure}

\subsection{Transport properties of a TADPole in a Brinkman fluid}
\label{sctn:fricPass}

Having established an MPCD method for flows subjected to a Brinkman-like friction, we now study the effect of friction on both the diffusion coefficient and speed of a single TADPole. 
We consider a 2D system of size $L^2=200\times200$ with periodic boundary conditions.  The TADPoles are initially non-motile ($F=0$) and of size $\swimmerlength=4$. 
The range of friction parameter considered is $\fric\in[0,0.1]$. 
For $\chi=0$, the screening length is effectively set by the box, $\sim L$.

The effective rotational diffusion coefficient $\rotdiff'$ plateaus as $\brink$ increases (\fig{fig:fricRPass}). 
At high frictions $\fric$ (low $\brink$), $\rotdiff'$ is dampened, but as $\brink$ increases it rises to a maximum value.
To interpret these results, we consider the predicted hydrodynamic mobility of a TADPole subjected to friction (\sctn{sctn:frictiontrans}). 
The predicted rotational diffusivity not only depends on the friction through the Brinkman length, but the hydrodynamic radius $\ah$ of the monomers through the mobility of single bead and the body length $\swimmerlength$ through the perpendicular mobility of the TADPole. 
In the absence of friction, the predicted $\rotdiff'$ tends to a finite limit that is independent of the system size (\eq{eq:DR}). 
For strong friction, the hydrodynamic coupling is suppresed and $D_\mathrm{R}'$ is set by the single-bead mobility; the crossover lengthscale is set by the body length $\swimmerlength$. 
Fitting the predicted rotational diffusivity (\eq{eq:DR}) to simulated data, with only the hydrodynamic radius of a monomer as a free parameter, produces good agreement (\fig{fig:fricRPass}, dashed line). 
The hydrodynamic radius is found to be $\ah=(1.5\pm0.3)\times10^{-1}$. 

\begin{figure}[tb]
    \centering
    \includegraphics[width=0.49\textwidth]{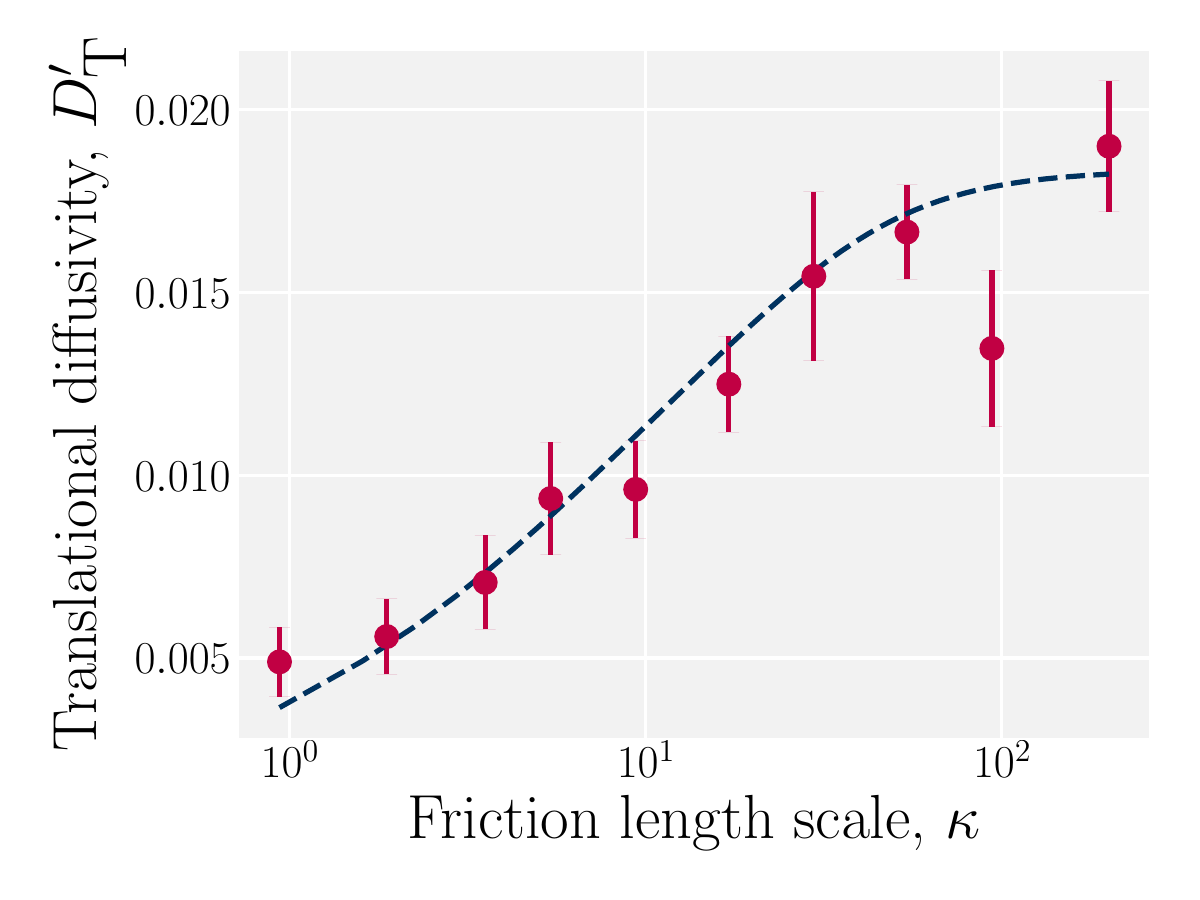}
    \caption{{\bf Influence of the friction length scale $\brink$ on the translational diffusion coefficient $\transdiff'$ of a TADPole of size $\swimmerlength=4$.} The theoretical curve (dashed lines) comes from \eq{eq:DT} and uses the hydrodynamic radius found from fitting the rotational diffusion (\fig{fig:fricRPass}). 
    }
    \label{fig:fricPass}
\end{figure}

Similar to the effective rotational diffusivity, the effective translational diffusivity $\transdiff'$ also is small for small $\brink$ (large friction) and rises to a plateau as $\brink$ increases (\fig{fig:fricPass}). 
Again the theoretically predicted value can be used to fit the simulation data (\sctn{sctn:frictiontrans}). 
However, unlike $D_\mathrm{R}'$, the effective translational diffusion coefficient has no finite limit as $\brink\to\infty$ in 2D. 
This is because the translational diffusivity grows logarithmically as $\ln(\brink/\ah)$ (\sctn{sctn:frictiontrans}; \eq{eq:DT}), which is a direct consequence of the Stokes paradox~\cite{happel2012low,punkkinen2005dynamics}. 
In 2D simulations with periodic boundary conditions, this divergence is cut off by the simulation box size, which regularises the solution. 
Translational diffusion coefficients obtained through simulations of passive TADPoles in Brinkman fluid display such a plateau (~\fig{fig:fricPass}, red markers). 
The regularised solution can be approximated with the monomer hydrodynamic radius $\ah$ set as the regularisation value using the value found for $\rotdiff'$, showcasing good agreement between the two-disks model and the data (\fig{fig:fricPass}, black dashed curve). 
The simulations likely have a lower plateau value than the theory due to the long timescale of momentum diffusion across the system. 

\begin{figure}[tb]
    \centering
    \includegraphics[width=0.49\textwidth]{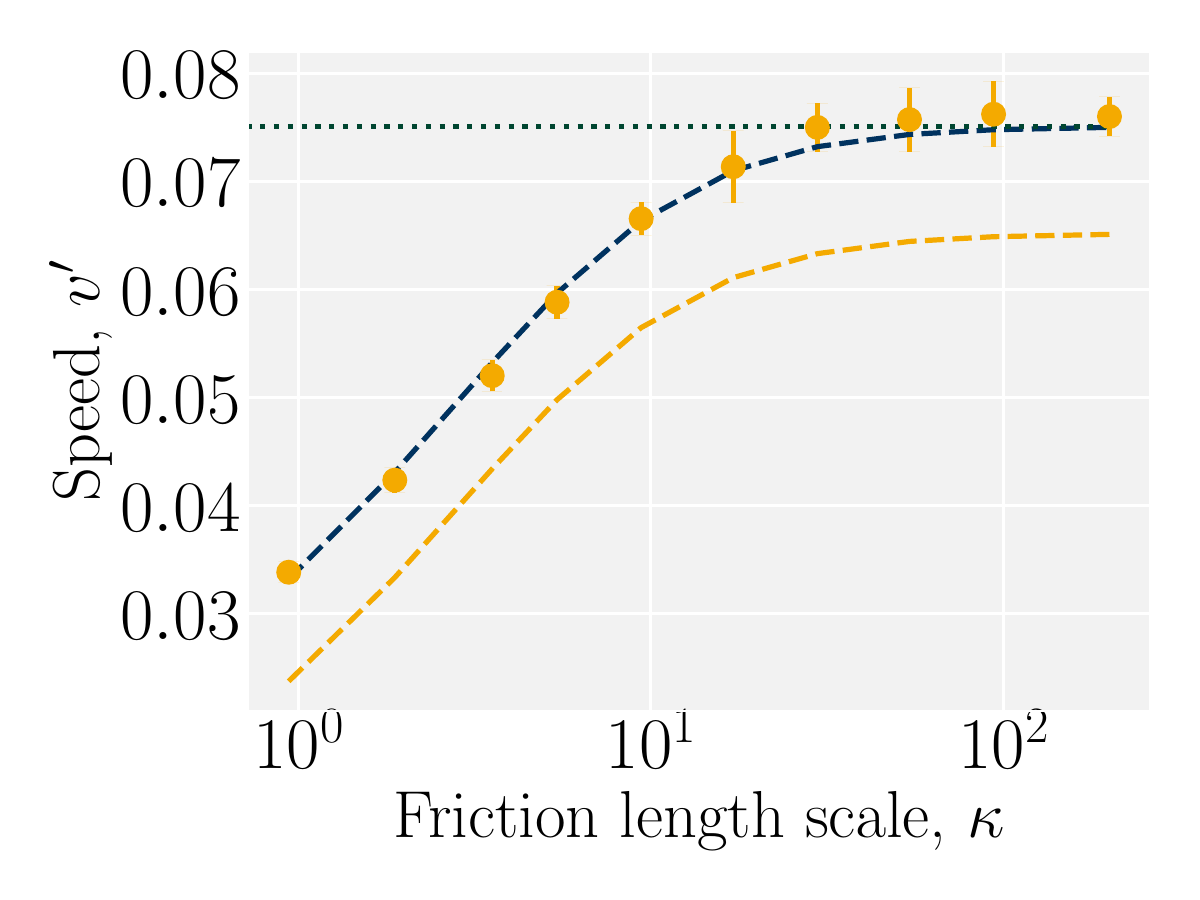}
    \caption{{\bf Influence of the friction length scale $\brink$ on the propulsive speed $v'$ of the TADPole of body length $\swimmerlength=4$ and swimming force $F=5$.} 
    The dashed lines are the theoretical prediction following \eq{eq:vswim} with either the same hydrodynamic radius as the diffusion coefficients (amber, showcasing a constant offset) or a smaller value $\ah^v=(6.2\pm0.3)\times10^{-2}$ (black curve).
    The dotted line is the $\kappa\to\infty$ ($\fric\to0$) limit. 
    }
    \label{fig:SpeedFric}
\end{figure}

We then consider the role of confinement-induced effective friction on a self-propelled TADPole. 
To study this effect, simulations are of a single TADPole in a system of size $L^2 = 200\times200$ with periodic boundary conditions, with the self-propulsion force set to $F=5$ and the dipole parameter set to $\dipole=4$. 
Since the TADPole propulsion speed in the absence of friction was found to be directly proportional to its thermal diffusion (\fig{fig:ActProp}), we expect the swimming speed to be modified at small $\brink$.
This expectation corresponds well to the simulations, with the speed $v'$ having a plateau at large $\brink$ and decreasing as $\kappa$ decreases (\fig{fig:SpeedFric}). 

As with the passive transport properties, the swimming speed of a TADPole in a frictional fluid can be predicted (\sctn{sctn:frictiontrans}). 
In the absence of friction, this solution yields a finite swimming speed, which is independent of the system size (\fig{fig:SpeedFric}, dotted line). 
This is in contrast to the logarithmic dependence of the effective translational diffusivity. 
Simulations of active TADPoles in systems subjected to varying Brinkman frictions follow this trend. 
\FIG{fig:SpeedFric} shows two curves from screened hydrodynamic theory (\eq{eq:vswim}). 
The first (\fig{fig:SpeedFric}; dashed amber curve) is the theory that uses the hydrodynamic radius found from fits of the rotational diffusion (\fig{fig:fricRPass}), which was found to work successfully for the translational diffusion (\fig{fig:fricPass}) but is found to underpredict the speed. 
The second (\fig{fig:SpeedFric}; dashed black curve) keeps the hydrodynamic radius as a fitting parameter and is able to accurately reproduce the data with $\ah^v=(6.2\pm0.3)\times10^{-2}$, which is a third of what was found from $\rotdiff'$. 
We suspect this is because the MPCD algorithm only reproduces hydrodynamics on length scales larger than the MPCD cell size $a$~\cite{Huang2012,Varghese2015}. 
Within a cell, momentum does not propagate hydrodynamically but is instead exchanged among all particles in the cell during each collision~\cite{Dahirel2018}. 
This makes the effective hydrodynamic distance between the head and back monomers shorter, coupling them slightly more strongly than expected from the far-field theory. 

Since $D_\mathrm{T}'$ depends on the system size in two dimensions and speed does not, we conclude that the swimming speed of a force-free TADPole is not directly proportional to its translational diffusion coefficient. Furthermore, friction does not only reduce the self-mobility of individual monomers but also screen the hydrodynamic coupling between them once 
$\brink\lesssim \dipole \ \swimmerlength$. 
The swimming speed $v'$ decreases more slowly with friction than the mobility does, which means that the Péclet number of a TADPole can directly be modified by changing the Brinkman friction it experiences.

\begin{figure}[tb]
    \centering
    \includegraphics[width=0.49\textwidth]{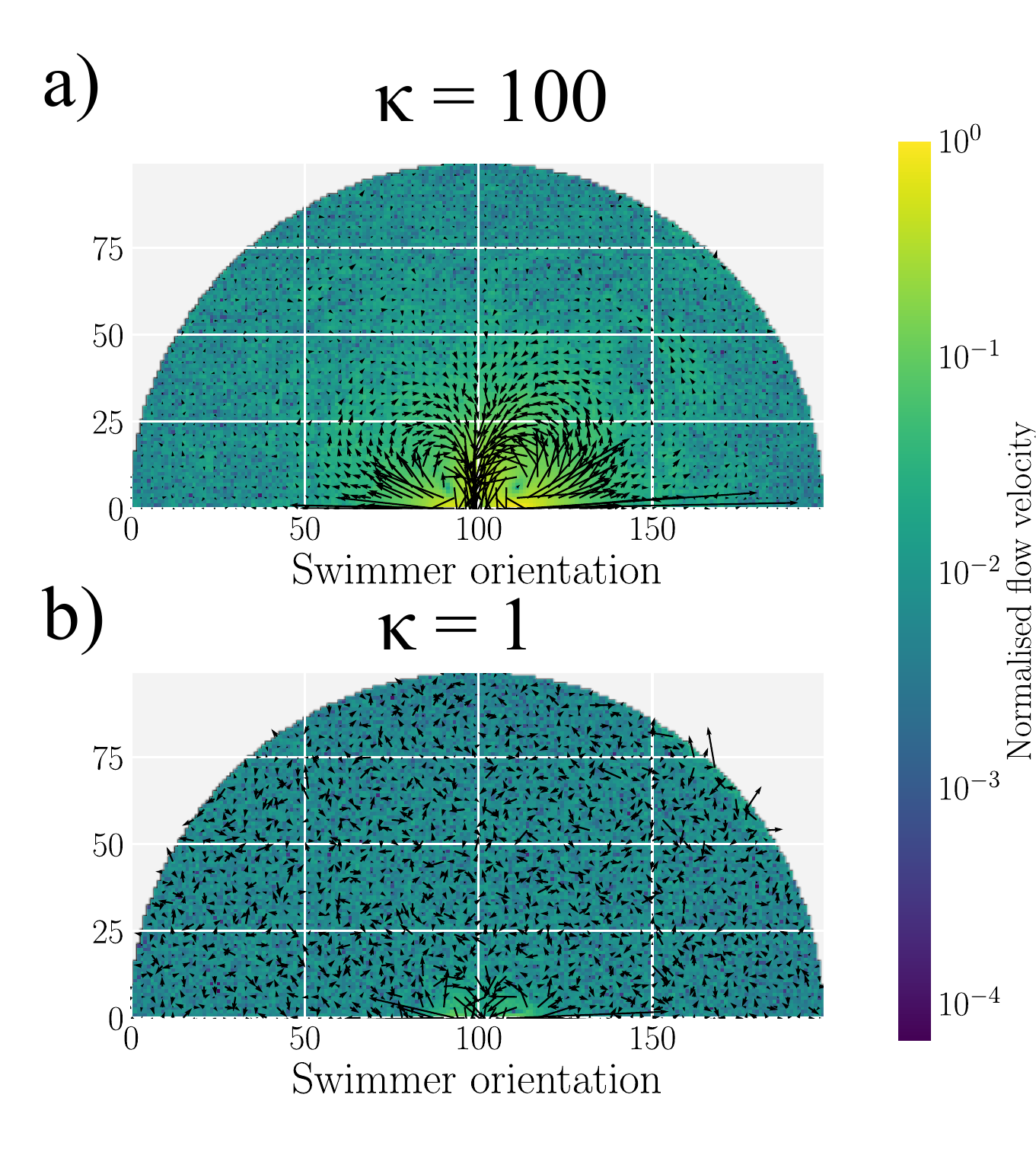}
    \caption{{\bf Averaged flow field due to TADPoles with the same properties ($\swimmerlength=4,\ \dipole=4,\ F=5,$ box size $200\times 200$) subjected to different friction length $\brink$.} a) At low friction, the dipolar shape is well conserved. b) For high frictions, thermal noise dominates and no clear flow can be seen.}
    \label{fig:twoflows}
\end{figure}

\subsection{Flow around a TADPole in a Brinkman fluid}
\label{sctn:BrinkFlow}

\begin{figure}[tb]
    \centering
    \includegraphics[width=0.49\textwidth]{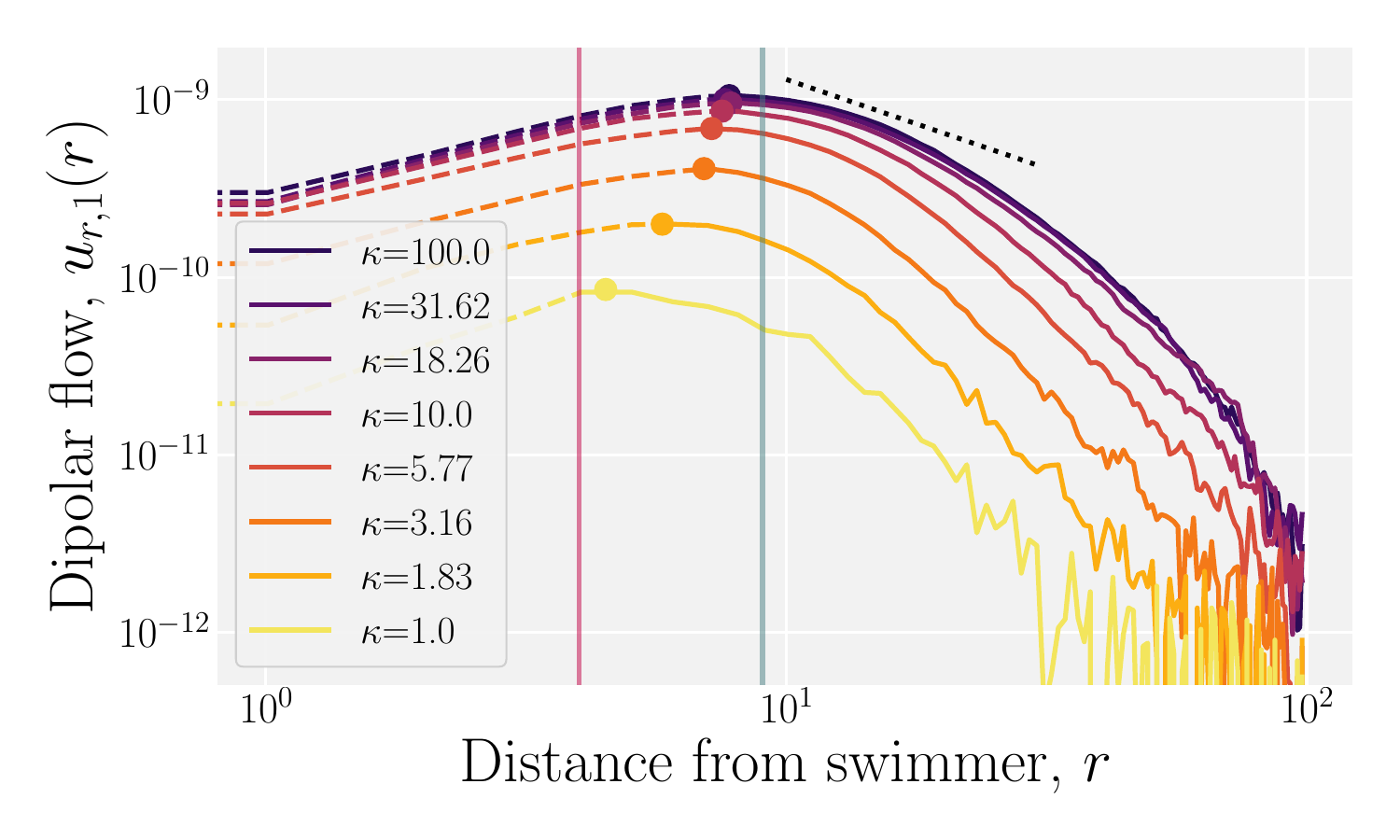}
    \caption{{\bf Influence of the friction length scale $\brink$ on the hydrodynamic dipole $u_{1,r}(r)$ generated by the TADPole as a function of distance from the swimmer $r$.} The dashed line corresponds to a power law of -1. The faded teal line corresponds to the friction-less hydrodynamic radius prediction from \eq{eq:dipolar}, and the faded crimson line to the steric repulsion length scale ($\swimmerlength$).}
    \label{fig:FlowFric}
\end{figure}

The introduced screening length scale $\brink$ modifies the hydrodynamic dipole that TADPoles induce on the fluid around them. 
The averaged flow fields keep the signature clover shape of dipolar flows, but their characteristic size decreases as the friction increases (\fig{fig:twoflows}). 
The theoretical prediction for the TADPole-induced flow is different since the Green's function for a Brinkman flow is different from Stokes flow (\sctn{sctn:frictiondipole}). 
In a Brinkman fluid, an ideal dipole is no longer a purely radial flow (\sctn{sctn:frictiondipole}). 
However, the component of the radial flow that would correspond to a Stokes dipole, $u_{r,1}(r)$ can still be extracted (\fig{fig:FlowFric}). 
At large friction length scales, the dipolar component decays with $r^{-1}$ as is expected for Stokes flow, but as friction increases, the overall magnitude of the dipolar flow is reduced and its effective radius $\hydradF$ is diminished (\fig{fig:FlowFric}). The $1/r$ power law that is expected for $\brink=\infty$ ($\fric=0$) only holds at intermediary distances for these large swimmers and flagella due to finite size effects. 

The dipolar components of the flows $u_{r,1}(r)$ exhibit maximums at position $\hydradF$, as was the case in 3D (\sctn{sctn:flow}).
The positions of the maxima are shown to vary between the expected value from \eq{eq:dipolar} (\fig{fig:FlowFric}, teal line) and a lower bound at ${\hydrad}^{'}=\swimmerlength$ (\fig{fig:FlowFric}, crimson line). In other words, the hydrodynamic length scale tends toward the steric excluded volume length scale as friction increases.

\begin{figure}[tb]
    \centering
    \includegraphics[width=0.49\textwidth]{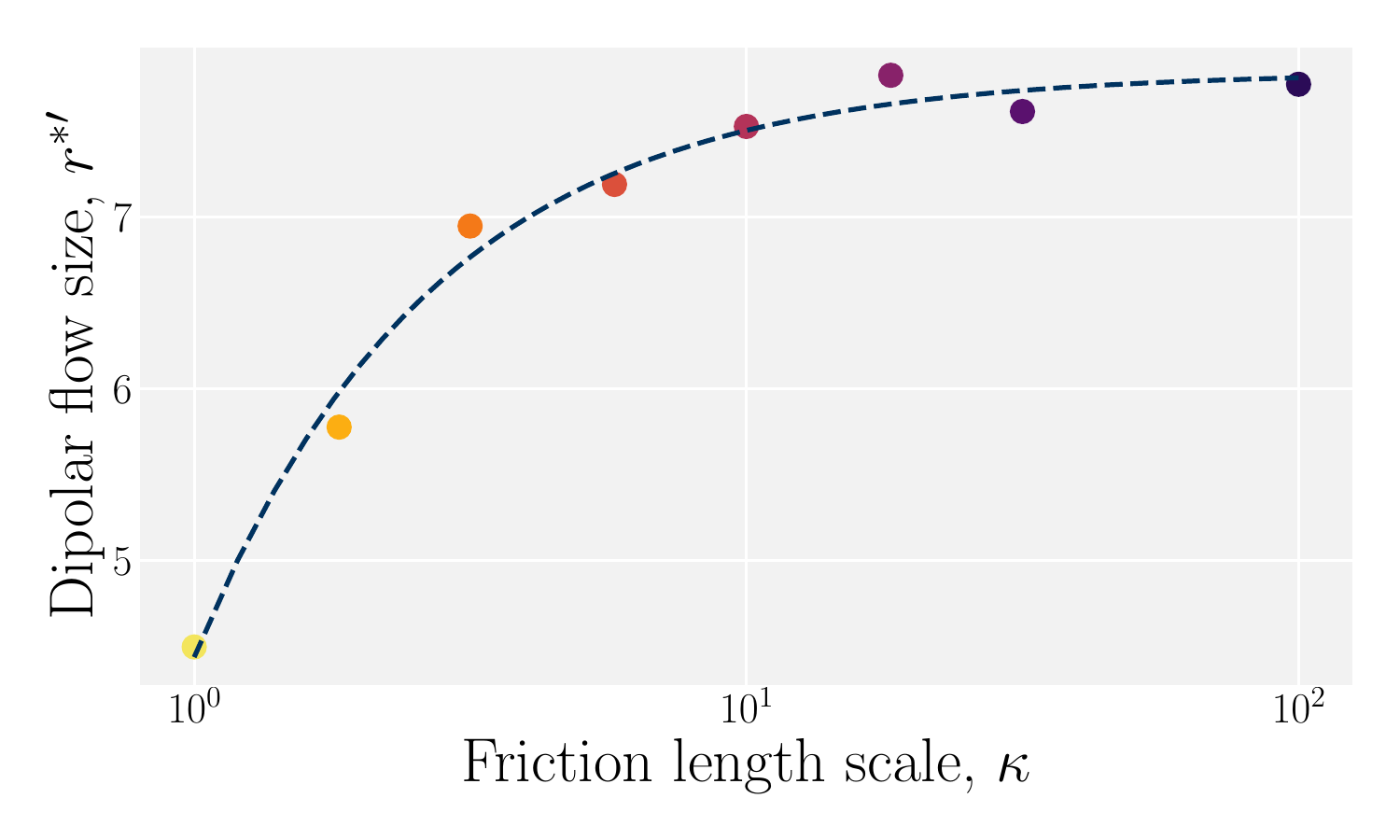}
    \caption{{\bf Influence of the friction length scale $\brink$ on the hydrodynamic length scale $\hydradF$.} The dashed line corresponds to an empirical fit with a power law of $-1$ (\eq{eq:rstarBrink}).}
    \label{fig:FlowFric2}
\end{figure}

The effective sizes of the dipolar flows $\hydradF$ decrease as the friction length scale is reduced (\fig{fig:FlowFric2}). 
This reduction is aptly captured by an empirically-motivated fit of \begin{equation}
    \hydradF = \hydrad\left(1-\frac{\alpha_\textrm{f}}{\brink}\right) , 
    \label{eq:rstarBrink}
\end{equation}
where $\hydrad$ corresponds to the effective size of a hydrodynamic dipole in 2D without friction and $\alpha_\textrm{f} = 0.43\pm0.01$ quantifies the length scale over which Brinkman friction dampens hydrodynamics in this framework. 

\section{Conclusions}
\label{sctn:conc}

This article has introduced a novel model for bacterial swimmers, which we have dubbed the Two-length Active Dumbbell diPole or TADPole. 
It builds on previous approaches for force-free swimmers and active polymers that did not have variable dipole strength~\cite{Ning2023,furukawa2014activity,deGraaf2016,sapl2025}. 
We refer to this model as a ``two-length'' model because it is characterised by a dumbbell, representing the body size of length $\swimmerlength$, and an effective flagella length $\dipole\swimmerlength$. 
This gives the TADPole model the ability to set the centre of the swimmers hydrodynamic dipole moment outside of the excluded volume of the cell body, offering a simulated realisation for the observed experimental phenomenon of flagellar overlap.
While we have quantified the model in the dilute limit of single swimmers, the anticipated benefit of the TADPole model is for applications of high density suspensions of swimmers in which flagella and cell bodies are likely to be found within the extent of each others flagella. 
Furthermore, it does so in a computationally convenient manner that does not require numerically intensive detailed models of specific flagella structures. 

We have implemented the TADPole model in a mesoscaled particle-based and thermalised hydrodynamic solver. 
The TADPole exhibits propulsive behaviour over short time scales, and effective diffusion after a longer timescale. 
This timescale depends on the length of the swimmer's body. 
The TADPole provides a minimal model for decoupling the body size and the spatial extent of the hydrodynamic dipole, and its behaviour is set by three parameters, self-propulsion force, and the two length scales, which are independently controllable and matchable to experimental bacteria. 
The bacterial speed scales linearly with self-propulsion force and drag. 
Likewise, the dipolar flows are controlled by the self-propulsion force and the effective flagella length. 
This provides flexibility and customisability, opening avenues for further research for systems that require computationally simple models that must none-the-less distinguish the principle length scales that characterise flagellated swimmers, particularly in the case of high density active suspensions. 

Additionally, we have addressed the role of hydrodynamic screening at surfaces by including a frictional term in the mesoscopic Multi-Particle Collision Dynamics (MPCD) algorithm to model flows within fluids that are strongly confined by immersed surfaces. 
This numerical approach will allow researchers to simulate screened hydrodynamics in 2D rather than simulating a full 3D system in the vicinity of no-slip surfaces. 
Details of the screened 2D flows differ quantitatively from the full 3D flows for short-ranged hydrodynamic interactions for separations below the confinement length scale~\cite{hu2015_scirep,Eisenstecken2016,qi2017,Mousavi2020,Fadda2020,Zantop2021,Zantop2022,martin2025}. 
However, the model captures the essential features of local dipolar hydrodynamics at length scales smaller than the screening length and suppressed flows at larger distances, but at a substantially reduced computational cost. 
This confinement-associated effective friction amounts to a Brinkman term with an associate Brinkman length and will allow frequently neglected physical aspects of swimming under strong confinement due to surfaces to be explored using an approach that is computationally effective. 

Together, this model allows future research to investigate independently the effect of size dependencies on bacterial interplay of bacterial size, dipole flows and screening lengths of surfaces. The TADPole model with screened 2D hydrodynamics can represent a numerically tractable approach to study the dynamics of swimming at surfaces that may involve complex obstacles at surfaces, complex fluids or the collective dynamics of many swimmers while being mappable to individual bacterial properties.

\section*{Author Contributions}

All authors contributed to the conception of the work. 
They also were involved in drafting or revising the article critically for intellectual content. 
All approved the final version.

\section*{Conflicts of interest}
There are no conflicts to declare.

\section*{Acknowledgments}
KT acknowledges funding from the Novo Nordisk Foundation. (Grant No. NNF18SA0035142 and NNF23OC0085012). 
GM thanks the UKRI Biotechnology and Biological Sciences Research Council (BBSRC) for financial support (National Biofilms Innovation Centre, Grant No. BB/R012415/1). 

\newpage
\appendix

\section*{Appendices}

\section{Implementation details}
\subsection{Cell Body Model}
\label{sctn:md}

In the TADPole model, the bacterial body is represented by a dimer (\fig{fig:swarm}c). 
Each bacterial \emph{swimmer}, labeled $s$, is represented as a dimer composed of two molecular dynamics (MD) monomers with a \emph{head} monomer at position $\vec{x}_s^\text{H}(t)$ and \emph{back} monomer at $\vec{x}_s^\text{B}(t)$, where $t$ denotes the simulation time. 
Instantaneously, they are separated by a distance $\swimmerlength_s(t) = \abs{\vec{x}_s^\text{B}-\vec{x}_s^\text{H}}$ and have a unit body axis $\ehat_s(t) = \left( \vec{x}_s^\text{H} - \vec{x}_s^\text{B} \right) / \swimmerlength_s$. 
The head and back monomers are bound by a Hookean (H) spring potential
\begin{align}
    \label{eq:hookean}
    U_\textrm{H}(\swimmerlength_s) &= \frac{k}{2} \left(\frac{\swimmerlength_s}{{r_0}} \right)^2,
\end{align}
with a non-dimensional rescaling parameter $r_0$ and spring constant $k$. The role of $r_0$ is to ensure that the equilibrium length of the TADPole remains the same relative to the set repulsive length scale.
Steric interactions between monomers are accounted for by a purely repulsive Weeks-Chandler-Anderson (WCA) potential \begin{align}
    \label{eq:WCA}
    U_\textrm{WCA}(r_{ij}) &= 4\epsilon \heaviside{r_c-r_{ij}} \left(\left(\frac{\sigma}{r_{ij}}\right)^{12} - \left(\frac{\sigma}{r_{ij}}\right)^6 + \frac{1}{4}\right), 
\end{align}
where $\epsilon$ is the strength of the potential, $\sigma$ is the monomer size, $\heaviside{\cdot}$ is the Heaviside step function, $r_c=\sqrt[6]{2}\sigma$ is the cutoff and $r_{ij} = \abs{\vec{x}_i-\vec{x}_j}$ with $i,j$ monomer indices. 
The swimmer body itself consists of only two points, which allows for easy implementation of high swimmer densities for large systems.
Monomer dynamics resulting from these interactions are integrated through a velocity Verlet scheme and are subject to thermal and drag forces from the fluid through inclusion in the MPCD algorithm (\sctn{sctn:mpcd}). 
In this work, the expected body length $\swimmerlength$ is set by MD length scales to be $\swimmerlength=\sigma=r_0$. 

\subsection{Multi-Particle Collision Dynamics}
\label{sctn:mpcd}

The MPCD algorithm discretises the fluid into $N$ point particles labelled by index $i$, which each have a mass $m_i$, velocity $\vec{v}_i$ and position $\vec{x}_i$. 
This framework alternates two steps: a \emph{streaming} step and a \emph{collision} step~\cite{Malevanets1999,Malevanets2000}.
During the streaming step, particle positions are updated ballistically
\begin{align}
     \vec{x}_i(t+\timestep) &= \vec{x}_i(t)+\timestep \ \vec{v}_i(t),
     \label{eq:streaming}
\end{align} 
where $\timestep$ marks the duration of the streaming.

For the collision step, the simulation space is discretised into a lattice of cells of size $a$. 
Each lattice cell, labelled by subscript $C$, contains a number of fluid particles $N_{C}$, and possesses an instantaneous centre of mass velocity $\vec{v}_{C}(t) = \av{\vec{v}_i}_C$, where $\av{\cdot}_C \equiv \left(\sum_{i}^{N_C} m_i \ \cdot\right) /\left(\sum_{i}^{N_C} m_i \right) $. 
The lattice is stochastically shifted between collision steps to ensure Galilean invariance~\cite{Ihle2001,Ihle2003}. 
The collision step updates the $i^\textrm{th}$ particle velocity according to the Andersen-thermostatted collision operation~\cite{noguchi2007particle,Gompper2009}
\begin{align}
    \vec{v}_i(t+\timestep) &= \vec{v}_{\textrm{C}}(t)+\vec{v}_i^{\textrm{rand}}(t)-\av{\vec{v}_j^{\textrm{rand}}(t)}_{C}+\timestep\frac{\vec{f}_i}{m_i},
    \label{eq:collision}
\end{align}
where $\vec{f}_i$ corresponds to external forces applied locally to the fluid packet and $\vec{v}^{\textrm{rand}}_i$ is a random velocity added to a given particle. 
This random velocity is sampled from a Maxwell distribution defined by the thermal energy $\kb T$. 
Subtracting the total amount of random velocity weighted by the cell's population ensures that the thermostat conserves momentum within each cell even though particles are subjected to thermal impulses.  

\begin{figure}[tb]
    \centering
    \includegraphics[width=0.49\textwidth]{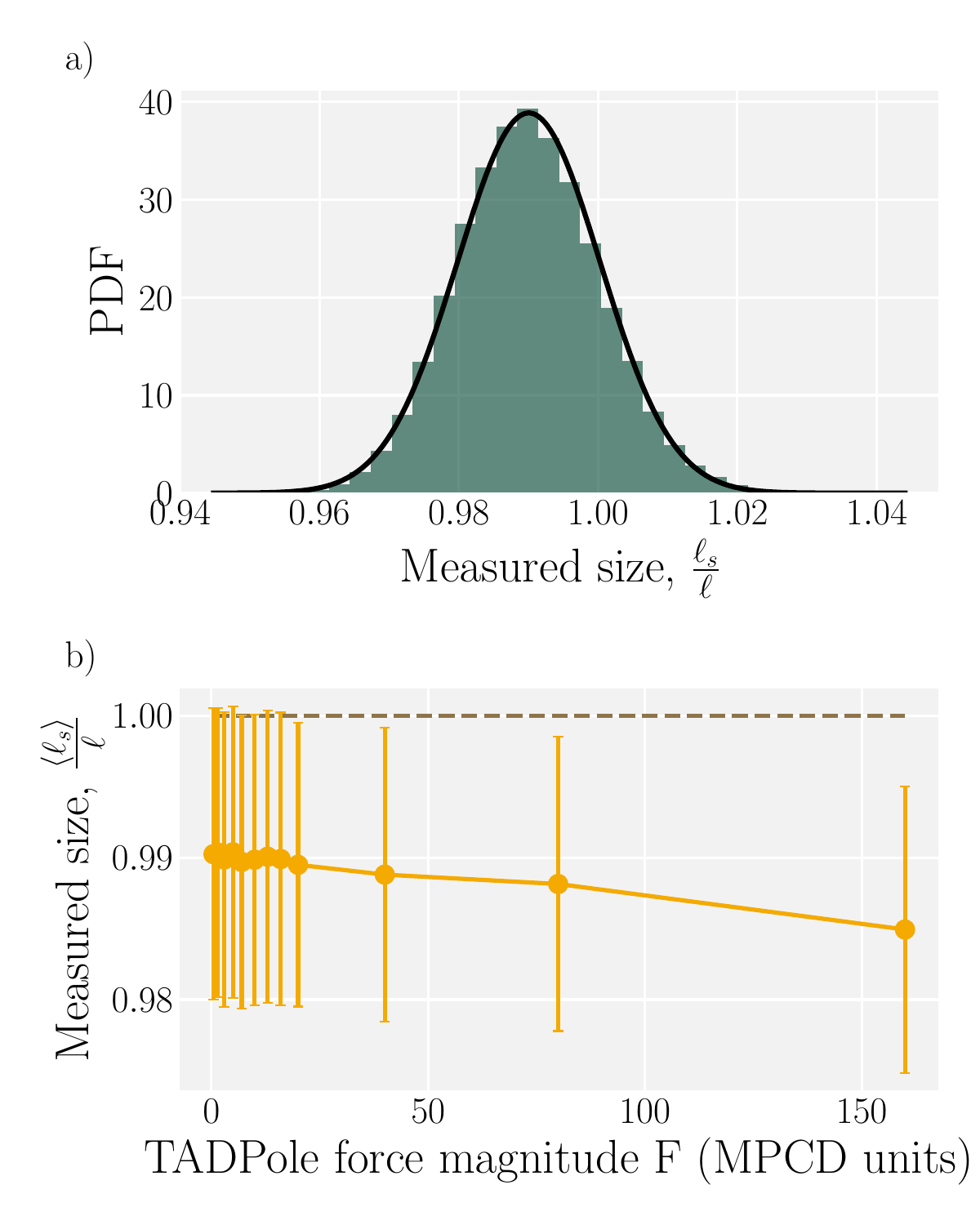}
    \caption{{\bf Average monomer separation of the TADPole model.} 
    {\bf (a)} Probability distribution function (PDF) of the relative monomer separations $\swimmerlength_s$ for TADPole of set size $\swimmerlength=4$ and propulsion force $F=5$. 
    A Gaussian fit reproduces the shape well, with mean $0.99$ and standard deviation $0.01$. 
    {\bf (b)} Average measured dimer size $\av{\swimmerlength_s}$ normalised by set value $\swimmerlength$ as a function of propulsion force $F$. 
    The input force can be varied over more than two decades without large variations. Errorbars represent standard deviation. 
    }
    \label{fig:DumbbellSep}
\end{figure}

\subsection{Cell body size}
\label{sctn:bodysize}

This section describes the size variations of dimers (\sctn{sctn:md}) when they are embedded in an MPCD fluid (\sctn{sctn:mpcd}). The distribution of separations between head and body monomers $\swimmerlength_s(t)$ is well approximated by a Gaussian probability distribution function centred on $\av{\swimmerlength_s}=(0.99\pm0.01)\swimmerlength$ (\fig{fig:DumbbellSep}a).
The mean value of $\av{\swimmerlength_s}$ is in excellent agreement with the analytically predicted equilibrium value $\swimmerlength_\textrm{eq} = 0.99 \ \swimmerlength$, which is obtained as the distance at which the WCA potential and the Hookean spring cancel each other (\eqs{eq:hookean}{eq:WCA}).
As the propulsion force is varied the measured TADPole length does not vary substantially (\fig{fig:DumbbellSep}b). 
This is because half of the force is applied to each monomer, which means that self-propulsion does not stretch the monomer separation.

\section{Mass, system size and dimensionality effects}
\label{sctn:massandsys}

\subsection{Diffusion of monomers}
\label{sctn:PointDiff}

\begin{figure}[tb]
    \centering
    \includegraphics[width=0.49\textwidth]{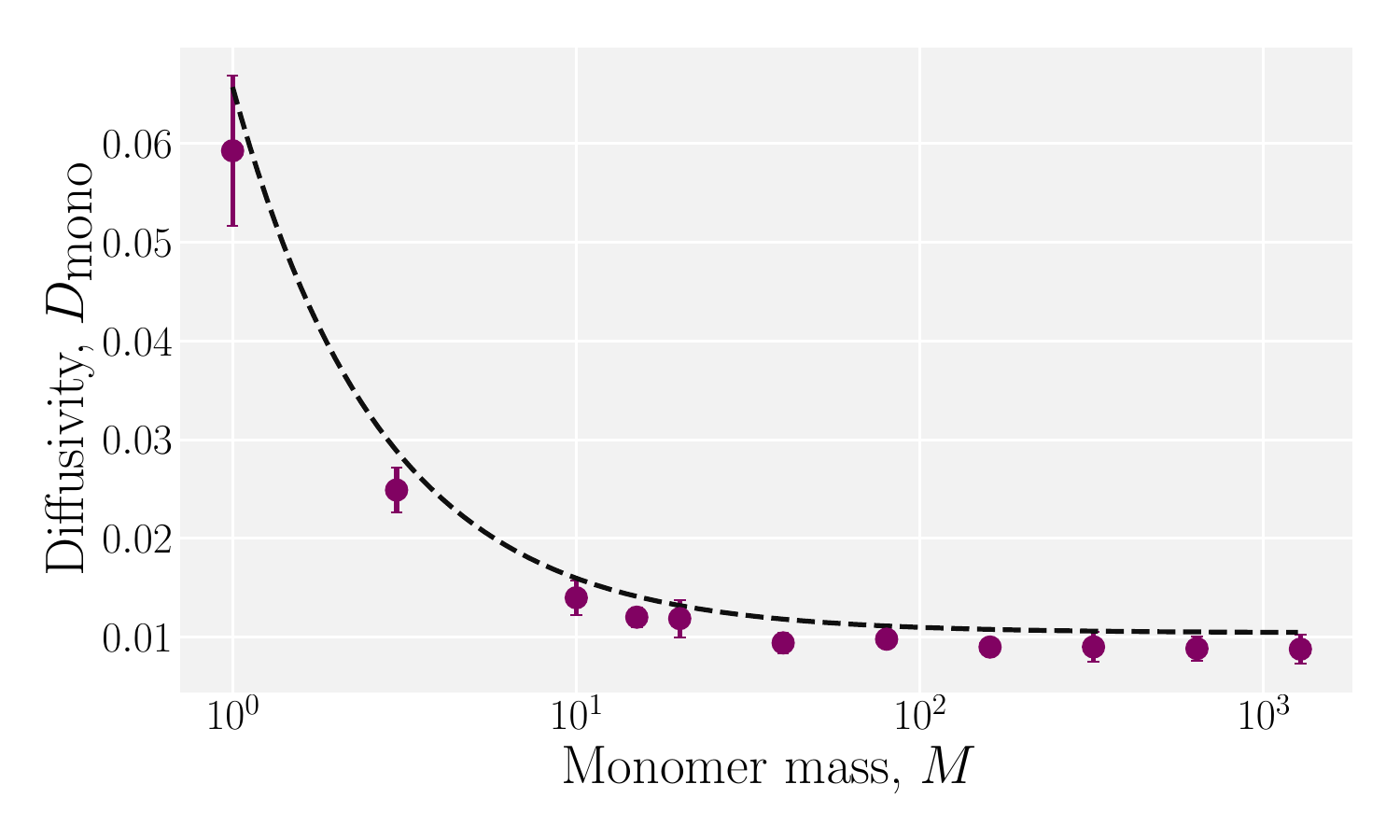}
    \caption{{\bf Diffusion coefficient of a single monomer as a function of its mass.} 
    The diffusion coefficient $\dm$ from 3D simulations (plum markers) decreases as monomer mass $M$ increases, until it plateaus. 
    Dashed line corresponds to a fit of \eq{eq:dm3}. 
    }
    \label{fig:3Dmass}
\end{figure}

For this section, the behaviour of a single monomer is explored, as a first step towards quantifying the TADPole model. 
For a single monomer, the only relevant transport coefficient is the translational diffusion coefficient $\dm$, where the subscript indicates a single monomer. 
For each parameter, fifteen repeats are averaged. 
The translational diffusion coefficients are found from the mean-squared displacements (MSD) $\av{ \Delta r^2(t) } = \av{ \left(\vec{r}(t_0+t) - \vec{r}(t_0)\right)^2} = 2\dim\transdiff t$ as a function of lagtime $t$ from initial times $t_0$ which are averaged in a box of size $L^3=60\times 60\times 60$. 
Two dimensional results are reported in \sctn{sctn:2D-mass}. 

In the limit that the monomer mass is the same as the fluid particles $M=m$, the diffusivity of the monomer is expected to correspond to the self-diffusivity of the fluid. 
The self-diffusivity the Andersen-thermostatted MPCD fluid has been analytically found to be
\begin{equation}
    D_\textrm{self}=\frac{\kbt \timestep }{m}\left(\frac{n}{n-1+e^{-n}}-\frac{1}{2}\right),
    \label{eq:dself}
\end{equation} 
where $\kbt$ represents the thermal energy in the system, $\timestep$ is the MPCD timestep, $n$ is the density of particles within a cell, and $m$ is the mass of a single MPCD particle~\cite{noguchi2008transport}. 
The more massive the MPCD particles, the smaller the self-diffusivity. 
However, here we are interested in the diffusion of a single massive monomer within an MPCD bath. 

In the limit of a large-particle, the Stokes-Einstein equation must hold and be independent of mass.  
To verify that monomer mass does not impact diffusivity, simulations varying a single monomer's mass $M$ (\fig{fig:3Dmass}). 
The diffusion coefficient of a point particle in MPCD is the same as the self-diffusivity of the fluid if the monomer mass $M$ is sufficiently light, and decays to a constant if $M$ is larger than the mass of an MPCD cell (\fig{fig:3Dmass}). 
The large-mass limit differs quantitatively in two and three dimensions, but remains in the same order of magnitude (\sctn{sctn:2D-mass}). 
In both cases, the large-mass value is approached as the mass of the monomer $M$ reaches the mass of an entire MPCD cell, $m\av{N}_c=20$. 
This can be understood by considering that MPCD resolves the Navier-Stokes equation at the level of an MPCD cell of size $a$~\cite{Yeomans2006}. 
Therefore, a change of regime is expected when a monomer reaches a mass equal to the total mass of a cell, $M=m\av{N}_c$. 
Indeed, the constant diffusivity is approached around $m\av{N}_c$ (\fig{fig:3Dmass}). 
To take this large-mass limit into account, a fit of the form 
\begin{equation}
    \dm = D_\textrm{self}+D_0,
    \label{eq:dm3}
\end{equation} 
is used, where $D_\textrm{self}$ follows \eq{eq:dself} and $D_0$ represents the large-mass limit. 
In 3D, the limiting value is $D_0 = (1.0\pm0.1) \times 10^{-2}$. 
In 2D, $D_0=(2.1\pm0.2)\times10^{-2}$ (\sctn{sctn:2D-mass})
This fit agrees well with the data, up to large monomer masses (\fig{fig:3Dmass}, dashed line). 

The Stokes-Einstein equation 
\begin{equation}
    \label{eq:stokesEinstein}
    D_\textrm{T} = \frac{\kbt}{\drag},
\end{equation} 
predicts that the translational diffusion coefficient $D_\textrm{T}$ of a particle immersed in a low-Reynolds fluid, where $\drag$ is the hydrodynamic drag. 
The value of the drag depends on the shape of the particle as well as the boundary condition of its surface. 
It generically takes the form $\drag\equiv g\cdot\visc\cdot r$ where $\visc$ is the dynamic viscosity of the fluid, $r$ is the characteristic size and $g$ encompasses shape and boundary-related constraints~\cite{kim2005,happel2012low}. 
For a non-slip impermeable sphere of radius $r$, $g = 6\pi$~\cite{kim2005}; $g = 4\pi$ for a perfect slip sphere~\cite{happel2012low}; $g = 6\pi\left(2+3\lambda\right)/\left(3\left[1+\lambda\right]\right)$ for a spherical droplet with viscosity ratio $\lambda=\visc_\textrm{droplet}/\visc$~\cite{happel2012low}; and the value of $g$ depends on aspect ratio and orientation for ellipsoidal particles~\cite{probstein2005physicochemical}. 
We should not expect any of these expressions to hold exactly for an MD monomer in an MPCD fluid, but they provide a helpful comparison point. 
Measuring the value of $g$ for a massive monomer suspended in an MPCD fluid using the Andersen-MPCD viscosity~\cite{noguchi2008transport} and setting $\kbt=1$, one finds $g = \kbt/\left( D_0\cdot\visc\cdot\frac{a}{2}\right) = 11.4 \pm 1.1$ in 3D (see \sctn{sctn:2D-mass} for 2D). 

These diffusion coefficients correspond to the behaviour of a neutrally buoyant particles in an MPCD bath and so they will be useful comparison point in the next section, which looks at the effect of thermal diffusion in the TADPole model. 
The default mass for a monomer in the TADPole model is $M=20$, which corresponds to the mass of an entire MPCD cell, and it sets TADPole diffusivity in the neutrally buoyant plateau (\fig{fig:2Dmass},\fig{fig:3Dmass}). 
It will not be changed throughout this work.

\subsection{Monomer mass in 2D}
\label{sctn:2D-mass}
\begin{figure}[tb]
    \centering
    \includegraphics[width=0.49\textwidth]{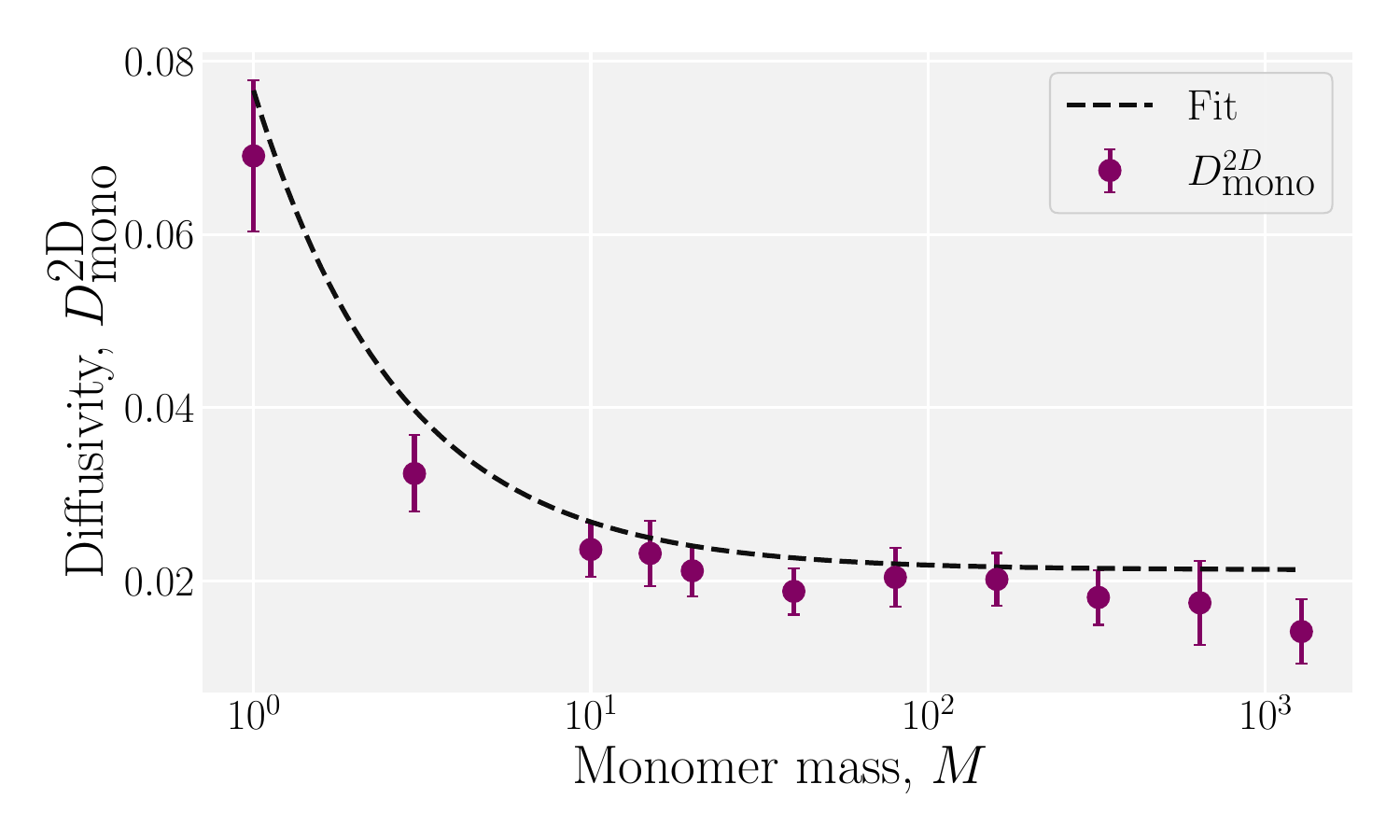}
    \caption{
    {\bf Diffusion coefficient of a monomer in a 2D system as a function of its mass.} 
    The diffusion coefficient of a single monomer $\dm$ (plum markers) decreases as the monomer mass $M$ increases, until it reaches a plateau. 
    Dashed line corresponds to a fit of \eq{eq:dm3}. 
    }
    \label{fig:2Dmass}
\end{figure}

In two dimensions, 15 repeats of simulations each containing one massive point-particle of a mass $m\in[1:1280]$ in a box of size $L^2=200\times200$ reveal the effect of mass on diffusivity in MPCD (\fig{fig:2Dmass}). 
The monomer's diffusion coefficient $\dm^{2D}$ is extracted following the same algorithm as \sctn{sctn:passive}, and seen to decrease as a function of $M$ before reaching a plateau (\fig{fig:2Dmass}). 
The plateau is accounted for by \eq{eq:dm3}.
This fit agrees well with the data, up to large monomer masses (\fig{fig:2Dmass}, dashed line). 
The fit value of $D_0^{2D} = (2.1\pm0.2)\times 10^{-2}$ agrees with the $M \gg m$ data in \fig{fig:2Dmass}. 
For low masses, this behaviour is in line with the expected expression for the self-diffusion of an MPCD fluid particle (\eq{eq:dself})~\cite{noguchi2008transport}, but at large $M$ differs from the 3D value (\fig{fig:3Dmass}). 

In two dimensions, the Stokes equation can not be solved around a non-slip disk~\cite{landau1987fluid} and a similar drag calculation can only be done by looking at the low Reynolds expansion~\cite{proudman1957expansions}. 
This insolvability of the flow around a disk is called the Stokes paradox~\cite{happel2012low}, and it is symptomatic of the challenges of low Reynolds hydrodynamics in two dimensions. 
The diffusivity is known to vary logarithmically with particle size and system size~\cite{falck2003dynamics,punkkinen2005dynamics}. 
These challenges can be alleviated by introducing a non-dissipative friction that takes into account the fact that quasi-2D flows necessarily occur close to boundaries.

\subsection{TADPole diffusion in 2D}
\label{sctn:2D-diff}

\begin{figure}[tb]
    \centering
    \includegraphics[width=0.49\textwidth]{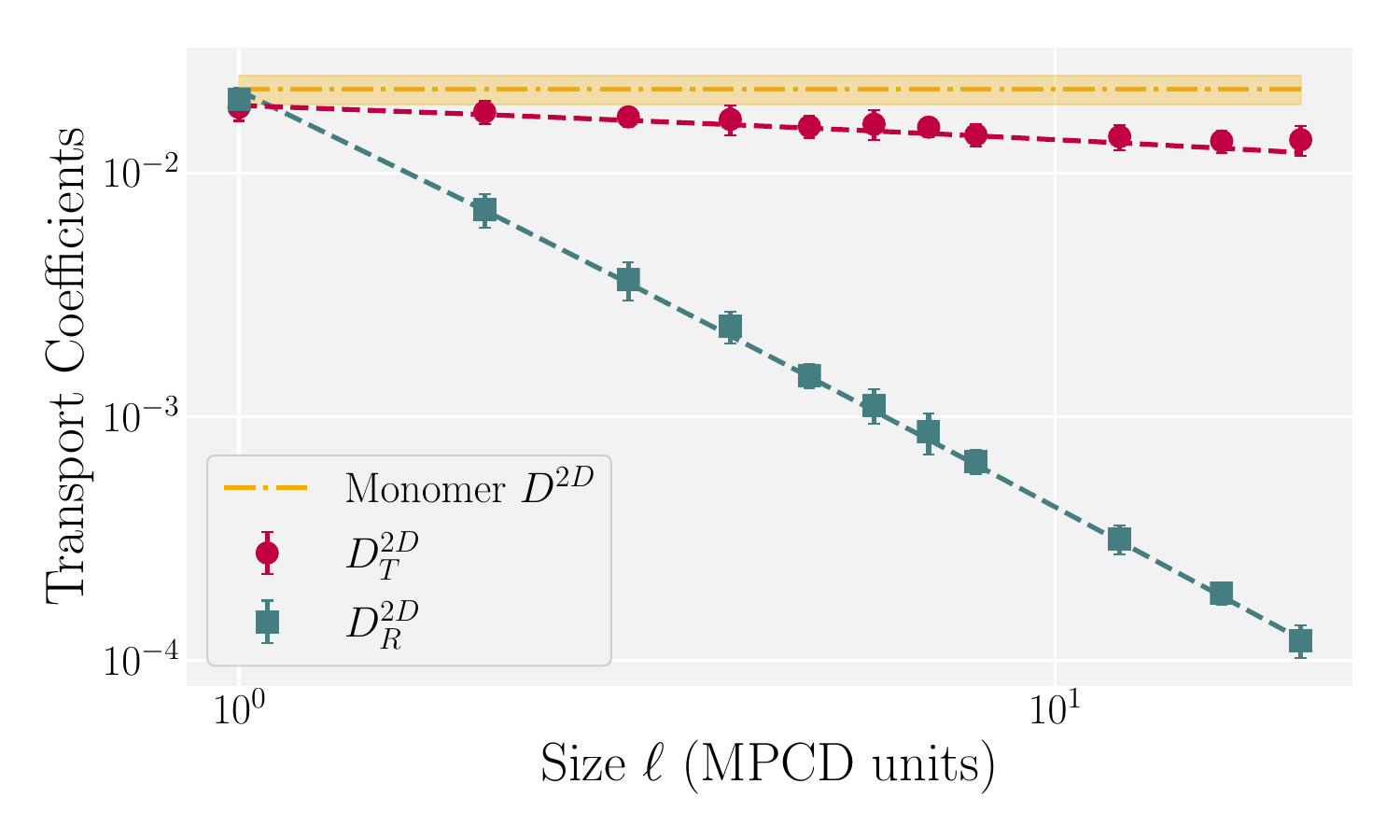}
    \caption{{\bf Transport coefficients of a non-motile TADPole in a 2D system.}
    The translational diffusion coefficient $\transdiff$ (crimson curve) is roughly constant with body size $\ell$, with a value slightly smaller than the translational diffusion coefficient of a single monomer (amber curve). The exact dependency of translational diffusion on dimer size is given by \eq{eq:2Dmob}.
    The rotational diffusion coefficient $\rotdiff$ decreases as the TADPole length increase, following a power law of $-2$ (teal dotted line).}
    \label{fig:2Dsize}
\end{figure}

The value of the translational diffusion coefficient $\transdiff^{2D}$ can be obtained from the mobilities of a point particle in 2D MPCD as \begin{equation}
    \transdiff^{2D}=\frac{\kbt}{2}\left(\mob^{2D}_0(\ah,L)+\frac{\mob^{2D}_\parallel(\swimmerlength,L)+\mob^{2D}_\perp(\swimmerlength,L)}{2}\right)
    \label{eq:2Dmob}
\end{equation}
where the mobilities $\mob^{2D}_0,\,\mob^{2D}_\parallel,$ and $\mob^{2D}_\perp$ all depend on system size due to the form of the Oseen tensor in 2D~\cite{happel2012low}. This prediction agrees very well with the measured data (\fig{fig:2Dsize}, crimson curve). The rotational diffusion coefficient can be predicted in a similar manner as \begin{equation}
    \rotdiff^{2D}=\frac{2\kbt}{\swimmerlength^2}\left(\mob^{2D}_0(\ah,L)-\mob^{2D}_\parallel(\swimmerlength,L)\right),
    \label{eq:2DmobRot}
\end{equation}
which exhibits the expected power law of -2 in $\swimmerlength$ (\fig{fig:2Dsize}).

\subsection{TADPole propulsive speed in 2D}
\label{sctn:2D-swim}

\begin{figure}[tb]
    \centering
    \includegraphics[width=0.49\textwidth]{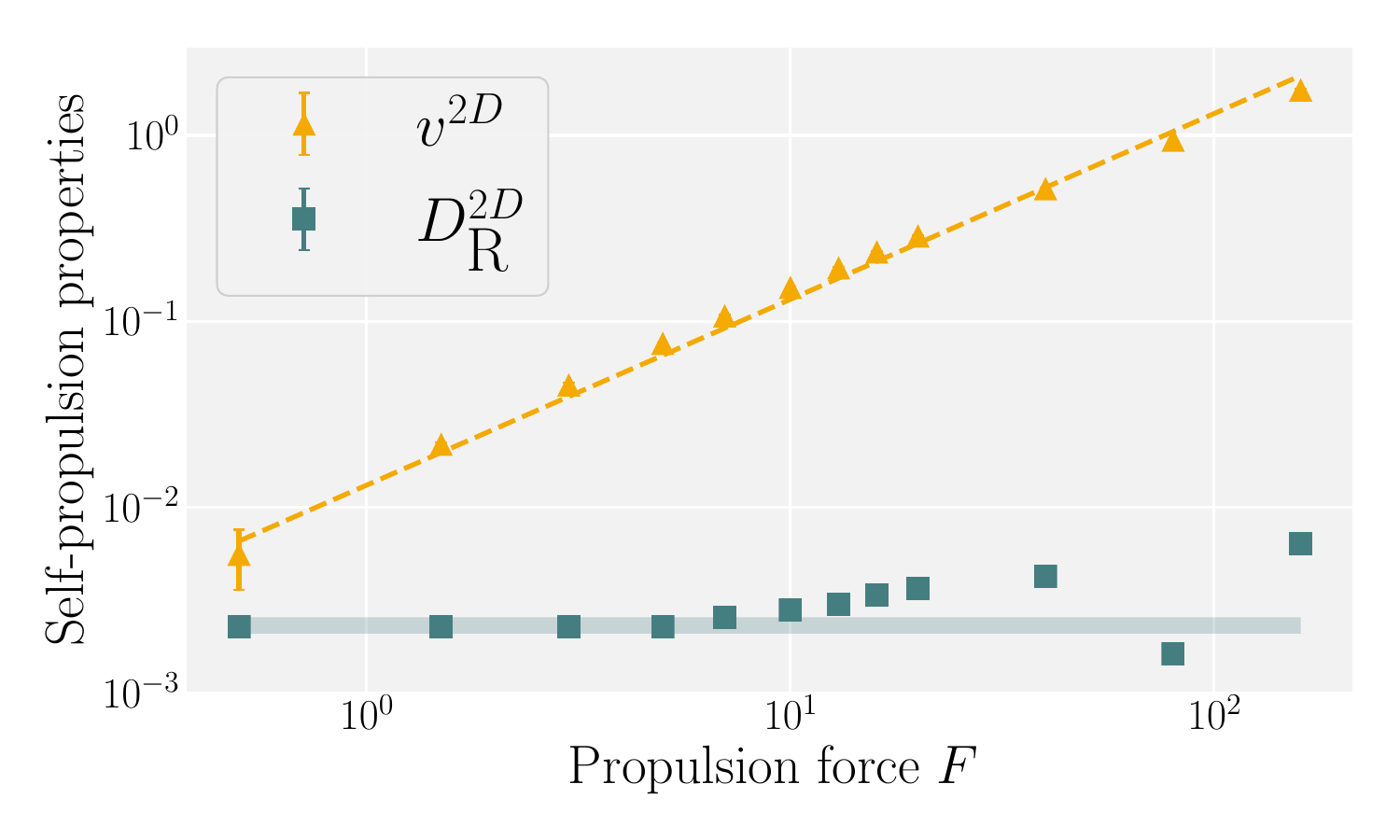}
    \caption{{\bf Self-propulsion properties of a TADPole in a 2D system.} The swimming speed $v$ as a function of propulsion force $F$ increases linearly, while the rotational diffusion coefficient $\rotdiff$ does not. The shaded area corresponds to the rotational diffusion coefficient of a passive dimer of the same size and its measured uncertainty.}
    \label{fig:2Dforce}
\end{figure}

There is a linear relationship between propulsion force $F$ and TADPole speed in 2D (\fig{fig:2Dforce}; amber data points), similar to what was observed in 3D (\fig{fig:ActProp}). 
As in 3D, it can be postulated to be \begin{equation}
     v^{2D}=\frac{F}{2}\Big(\mob^{2D}_0+\mob^{2D}_\parallel(\swimmerlength)-\mob^{2D}_\parallel(\dipole\,\swimmerlength)-\mob^{2D}_\parallel((\dipole+1)\,\swimmerlength)\Big),
\end{equation}
and this prediction matches the measured data well (\fig{fig:ActProp}, amber data points and curve).
The rotational diffusion coefficient $\rotdiff^{2D}$ does not vary significantly as a function of $F$ (\fig{fig:ActProp}, teal data points). 

\section{Decomposing flows solving the Stokes equation}
\label{sctn:stokesdecomp}

\subsection{Discretisation Effects}
\label{sctn:decompDiscrete}

The discrete nature of the MPCD grid introduces errors during numerical integration of the flow field. 
These can be limited by using grid-based interpolators so that the flow field can be estimated at any point with greater precision. To do so, at each time point the flow in every MPCD cell is shifted and reoriented such that the TADPole is in the centre of the simulation box. The time-average of this flow is periodically written to a text file, which is then used to perform an azimuthal average in the case of three dimensional simulation. 
The symmetric dipolar flow $u_{1,r}(r)$ is measured with a fixed discretisation of angles. The grid-like nature of MPCD means that when going through this procedure, the same grid square has its value called several times, for different positions. This leads to a jaggedness in the resulting curve, which can be corrected by making a finer grid through interpolation~\cite{2020SciPy-NMeth}.

\subsection{Green's functions of the Stokes equation}
\label{sctn:greens}
Fluids simulated in MPCD solve the Stokes equation  \begin{equation}
    \visc\laplace \vec{v}(\vec{r}) -\grad p(\vec{r}) = \vec{F}(\vec{r}),
    \label{eq:stokeseq}
\end{equation}
at the coarse grained level~\cite{de2012flow}, where $\vec{v}$ is the fluid's velocity, $\visc$ its viscosity, $p$ its pressure, and $\vec{F}$ is the sum of all forces applied to the fluid. To obtain a Green's function for this equation, this equation is solved for the special case of the force applied to the fluid being singular and point-like ($\vec{F}(\vec{r})=\vec{F}\times\delta(\vec{r})$), under the condition that $\vec{v}(\vec{r})\rightarrow 0$ for $|\vec{r}|\rightarrow \infty$. This yields a tensor $\tens{G}$, which can be contracted with any point force $F$ to give the relevant flow response. In three dimensions, it takes the form 
\begin{align}
    \tens{G}_\text{3D} &= \frac{1}{8\pi\visc}\left(\frac{\identitymatrix}{r}+\frac{\vec{r} \vec{r}}{r^3}\right),
        \label{eq:Greens3d}
\end{align} 
where $\identitymatrix$ is the identity matrix and $\vec{r}\vec{r}$ represents the outer product of $\vec{r}$ with itself~\cite{kim2005}. In two dimensions, it is 
\begin{align}
    \tens{G}_\text{2D} &= \frac{1}{4\pi\visc}\left[\ln\left(\frac{\mathcal{L}}{r}\right) \identitymatrix + \frac{\vec{r}\vec{r}}{r^2}\right],
    \label{eq:Greens2d}
\end{align} 
where $\mathcal{L}$ is a length scale associated to the characteristic size of recirculation loops, typically assumed to be the system size $L$~\cite{di2008hydrodynamic}. 
Since \eq{eq:stokeseq} is linear with respect to $\vec{v}$, the response to several point forces can be contructed by adding the individual responses together. 

\subsection{Theoretical TADPolar flow}
\label{appendix:flow}

Since the Stokes equation is linear in $\vec{v}$ (\eq{eq:stokeseq}), a theoretical prediction for the flow field $\vec{u}(\vec{r})$ produced by a TADPole at position $\vec{r}$ can be constructed by adding a Stokeslet at each position where a force is applied to the fluid (\fig{fig:swarm}c). 
The forces at these points are of unequal strength and orientation, since two are due to the body monomers at $\vec{r}$ and $\vec{r}-\swimmerlength \ehat$ with magnitude $F/2$, and the flagellar point at $\vec{r}+\dipole \ \swimmerlength\ehat$ with magnitude $F$. This gives the flow around the TADPole as
\begin{align}
    \textbf{u}_\textrm{TAD} &= -F\textbf{G}(\textbf{r} - \dipole \ \swimmerlength \hat{\textbf{e}}, \ \hat{\textbf{e}})+\frac{F}{2}\textbf{G}(\textbf{r},\hat{\textbf{e}})+\frac{F}{2}\textbf{G}(\textbf{r}+\swimmerlength \hat{\textbf{e}}, \ \hat{\textbf{e}}) \nn,
\end{align}
where the first term represents the point force applied at the TADPole's tail-end, and the next two terms represent the forces applied at each point of the dumbbell. 
This expression can approximated far from the swimmer by a directional Taylor expansion along the force axis:
\begin{align}
    \textbf{u}_\textrm{TAD}(\textbf{r}) 
    &\approx -F\sum_{k=1} \frac{\swimmerlength^k}{k!}\left(\frac{(-1)^k}{2}-d^k\right) (\hat{\textbf{x}}\cdot\nabla)^k\textbf{G}(\textbf{r}, \ \hat{\textbf{x}}) \\
    &\approx\swimmerlength F\left(\dipole+\frac{1}{2}\right)\textbf{u}_1(\textbf{r})+\mathcal{O}\left(\swimmerlength^2\right)
    \label{eq:Taylor}
\end{align}
where $\textbf{u}_\textrm{TAD}(\textbf{r})$ denotes the flow at point $\textbf{r}$ created by a TADPole with a size $\swimmerlength$, a dipole moment $\dipole$ and a swimming force $F$ applied along the $\hat{\textbf{x}}$ axis, $\textbf{u}_1(\textbf{r})$ is the expression for a dipolar flow, and $\swimmerlength F\left(\dipole+\frac{1}{2}\right)$ is the dipolar strength.  

The approach described so far relies on a Taylor expansion about the TADPole body. In the algorithm used for this work, the expansion is taken about the position $x_0$ hydrodynamic centre of the TADPole, which is located between the body and tail for $\dipole>1$. This shifts every term in \eq{eq:Taylor} by the same amount, which bears no difference to the dipolar component but modifies the higher contributions, with the power law kept the same but the exact coefficients modified. The next section showcases a convenient way to find any given moment's contribution to the flow and details the extraction of the dipolar moment.

\subsection{Higher order flows and decomposition algorithm}
\label{appendix:HOT}

\begin{figure}[tb]
    \centering
    \includegraphics[width=0.5\textwidth]{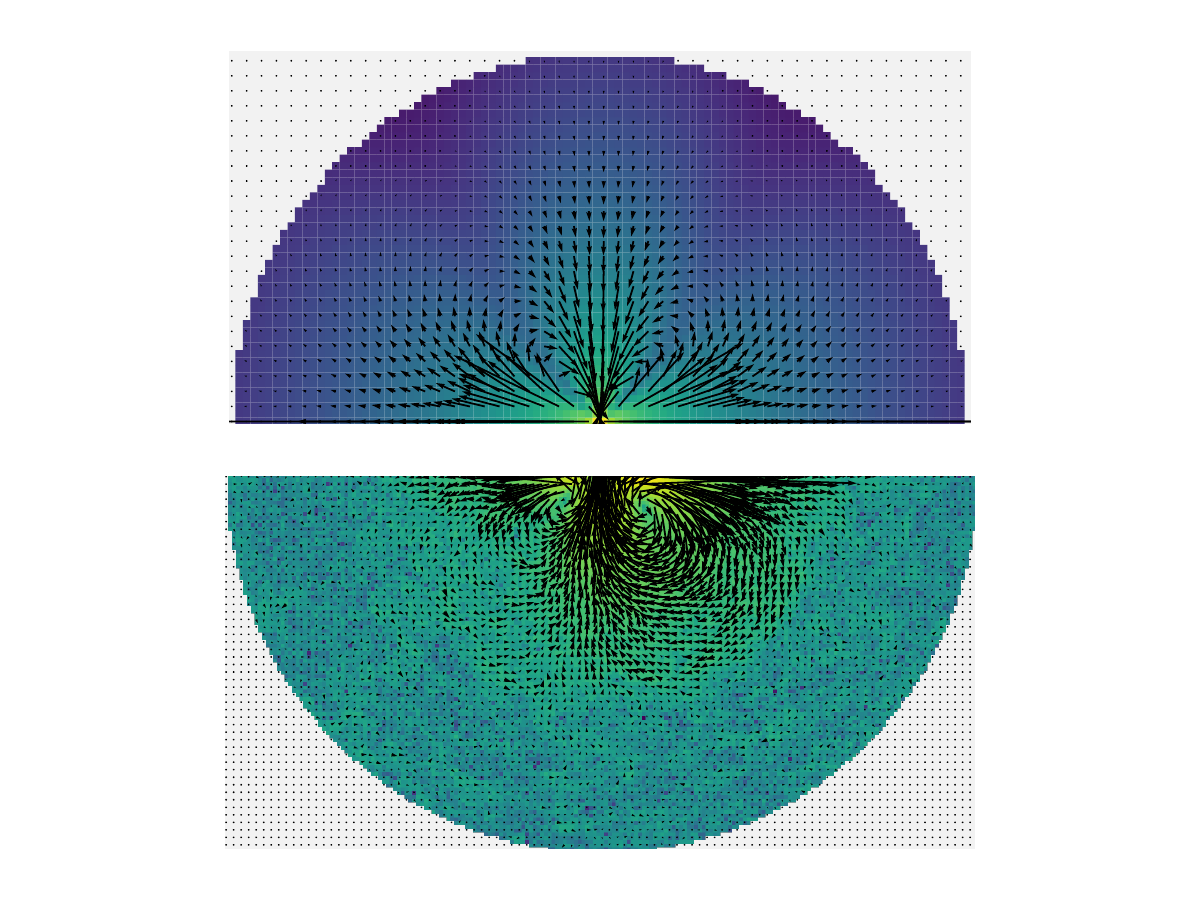}
    \caption{
    {\bf Dipolar field in a Brinkman fluid following \eq{eq:Brinkpole2d} (top) and from computational data (bottom).} Note the presence of recirculation loops of similar magnitude in each case. The theoretical prediction decays fast away from the dipole's centre (dark blue), following a power law of -3. The measured data tends towards the background noise due to thermal energy (blue-green).
    }
    \label{fig:brinkpole}
\end{figure}

As shown in \eq{eq:Taylor}, the TADPole model is force-free to zeroth order. However, it has non-zero higher moment contribution, the forms of which come from directional derivatives of the Stokeslet. In three dimensions, applying the directional derivative to \eq{eq:Greens3d} results in expressions of the form  
\begin{align}
    \vec{u}_n &= (-1)^n\frac{(n+1)!P_{n+1}(\cos(\theta))\hat{\vec{r}}-(n-1)n!P_{n}(\cos(\theta))\ehat}{r^{n+1}},
    \label{eq:3Dexpansion}
\end{align} where $\vec{u}_n$ denotes the $n^\textrm{th}$ moment of the flow, $\theta$ is the angle between $\hat{\vec{r}}$ and $\ehat$, $P_n(x)$ is the $n^{th}$ Legendre polynomial of $x$, and  and the expression holds for $n\geq1$. The proof of this expression can be done by induction.
In 2D, the same procedure starting from \eq{eq:Greens2d} gives
\begin{align}
    \vec{u}_n &= (-1)^n\frac{n!\cos((n+1)\theta)\hat{\vec{r}}-(n-1)(n-1)!\cos(n\theta)\ehat}{r^{n} }, 
    \label{eq:2Dexpansion}
\end{align}
which can be proven by induction as well. Functions of the form $\cos(n\theta)$ are known as Chebyshev polynomials.

\begin{figure}[tb]
    \centering
    \includegraphics[width=0.5\textwidth]{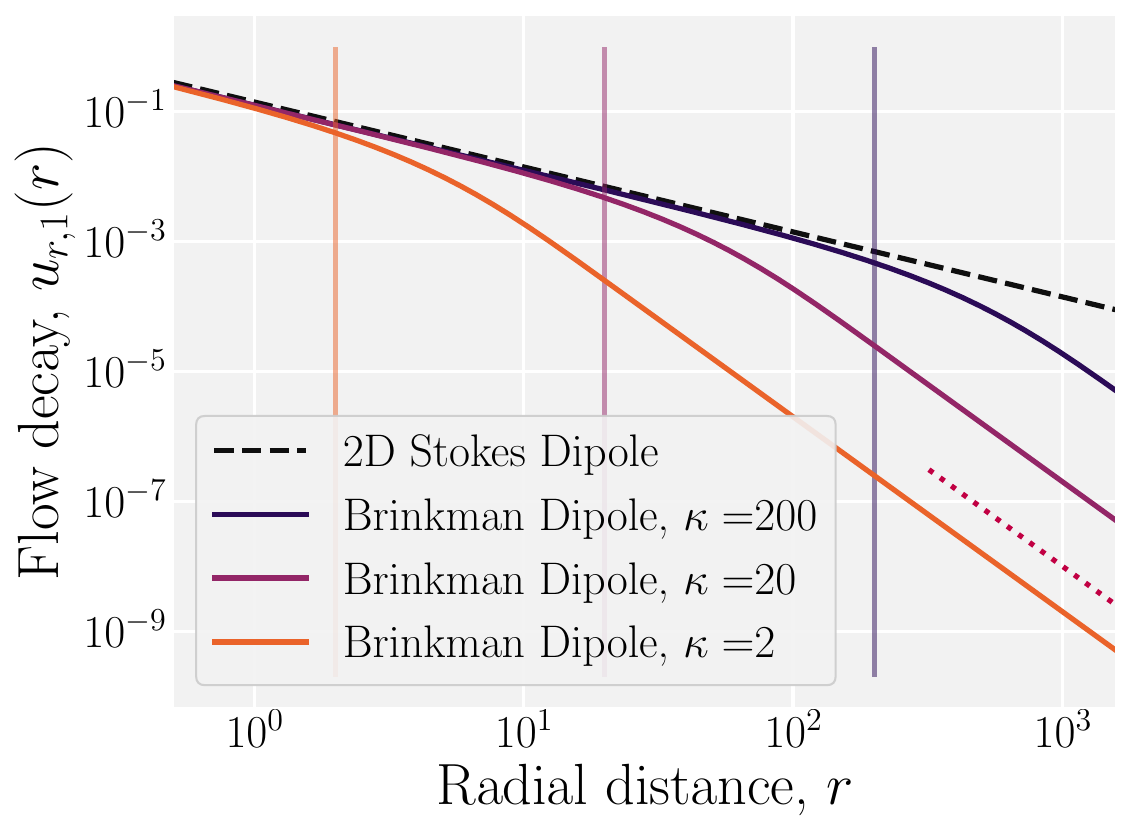}
    \caption{
    {\bf Dipolar component of theoretical dipole flow in a Stokes or Brinkman fluid.} The dipolar component $u_{r,1}(r)$ is obtained by integrating azimuthal contributions (\eq{eq:ExtDip}) for three different Brinkman lengths $\kappa$. 
    Vertical lines denote $\kappa$ for the corresponding coloured curve. 
    The Stokes force dipole decays inversely with the separation distance as $\sim r^{-1}$ (dashed line). 
    For $r\gg\brink$, the component follows a power law of -3 (dotted line). 
    }
    \label{fig:brinkpoleTheory}
\end{figure}

For both \eq{eq:3Dexpansion} and \eq{eq:2Dexpansion}, the case $n=1$ contains only radial contributions. This observation, coupled with the orthogonality of both Legendre and Chebyshev functions, leads to a simple expression to extract the dipolar contribution to the flow $\textbf{u}_\textrm{b}$ due a TADPole~\cite{deGraaf2016}: 
\begin{equation}
    u_{r,1}\equiv\int^\pi_{0}|\textbf{u}_\textrm{b}(r,\theta)|\omega(\theta)d\theta\
    \approx\sum^N_{j} \abs{ \textbf{u}_\textrm{b}\left(r,\frac{j\pi}{N}\right)} \; \omega\left(\frac{j\pi}{N}\right),
    \label{eq:ExtDip}
\end{equation}
where $N$ needs to be large and the orthogonality factors are  $\omega^{2D}(\theta)\equiv2\cos(2\theta)/\pi$ and $\omega^{3D}(\theta)\equiv 2P_2(\cos(\theta))/\pi$ with $P_2(x)$ the second order Legendre polynomial. Since terms for $n>1$ have non-radial components, $u_{r,1}$ is only an approximation of the dipolar component. It is also worth noting that this algorithm ignores recirculation loops due to its assumption of a purely radial flow. However, it allows us to retrieve an agreement between \eq{eq:dipolar} and computational data (\fig{fig:ADSFlowProf}). 

\subsection{Influence of Brinkman friction on TADPole transport properties}
\label{sctn:frictiontrans}

Hydrodynamically, the TADPole body is comprises two point-like monomers that exchange momentum with the fluid at their positions (\sctn{sctn:passive}). Its transport coefficients therefore follow from the mobilities of two beads in a 2D Brinkman fluid. For a single bead, its mobility is given by the Evans--Sackmann result~\cite{evans1988translational} for a disc translating in a sheet subject to friction,
\begin{align}
    \mob_0(\ah,\brink) = \left\{4\pi\visc\left[\frac{\ah^2}{4\brink^2} + \frac{\ah}{\brink}\,\frac{K_1(\ah/\brink)}{K_0(\ah/\brink)}\right]\right\}^{-1}, 
    \label{eq:mob0}
\end{align}
where $K_n$ are the modified Bessel functions of the second kind, and $\ah$ is the effective hydrodynamic radius of the monomer. The hydrodynamic coupling between the two beads separated by a distance $\swimmerlength$ apart comprising a TADPole body causes the mobilities of each monomer to increased relative to its solitary values (\eq{eq:mob0}). 
The mobility of the TADPole body follows from the 2D Brinkman Green's function (see \sctn{sctn:greens}), yielding
\begin{align}
  \mob_\parallel(\swimmerlength,\brink) &= \frac{1}{2\pi\visc}
     \left[\frac{\brink^2}{\swimmerlength^2}-\frac{K_1(\swimmerlength/\brink)}{\swimmerlength/\brink}\right],
  \label{eq:mupar}\\
  \mob_\perp(\swimmerlength,\brink) &= \frac{1}{2\pi\visc}
     \left[K_0(\swimmerlength/\brink)+\frac{K_1(\swimmerlength/\brink)}{\swimmerlength/\brink}-\frac{1}{(\swimmerlength/\brink)^2}\right],
  \label{eq:muperp}
\end{align}
for motion along and perpendicular to the orientation of the TADPole $\ehat$, respectively. For $\brink\to\infty$, \eqs{eq:mupar}{eq:muperp} reduce to the the 2D Oseen tensor, \eq{eq:Greens2d}.

These expressions allow us to estimate the diffusion coefficients of a passive TADPole. 
For a rigid dimer of length $\swimmerlength$, rotation moves the two beads in opposite directions perpendicular to the body axis, so that
\begin{align}
    \rotdiff'(\brink) &= \frac{2\kbt}{\swimmerlength^2} \left[\mob_0(\ah,\brink)-\mob_\perp(\swimmerlength,\brink)\right] \, .
    \label{eq:DR}
\end{align}
The limiting cases in \eq{eq:DR} indicate that, in the absence of friction, $D_\mathrm{R}'$ tends to a finite limit that is independent of the system size, while for strong friction the velocity fields around beads decouple, and $D_\mathrm{R}'$ is controlled by $\mob_0$. 

The translation diffusion coefficient can be estimated in a similar fashion. Averaging over orientations of the dimer gives
\begin{align}
    \transdiff'(\brink) &= \frac{\kbt}{2} \left[\mob_0(\ah,\brink)+\frac{\mob_\parallel(\swimmerlength,\brink) + \mob_\perp(\swimmerlength,\brink)}{2}\right].
    \label{eq:DT}
\end{align}
Unlike the effective rotational diffusivity, \eq{eq:DT} has no finite limit as $\brink\to\infty$ in 2D with the translational diffusion growing as $\ln(\brink/\ah)$. In a periodic box, this divergence is cut off by the box size, and \eq{eq:DT} is replaced by the lattice sum
\begin{align}
    \transdiff'(\brink,L) &= \frac{\kbt}{4\visc L^2} \sum_{\vec{k}\neq\vec{0}} \frac{\left[1+J_0(k\swimmerlength)\right]\,e^{-k^2s^2}}{k^2+\brink^{-2}} \, ,
    \label{eq:DT_box}
\end{align}
where $\vec{k}=(2\pi/L)\vec{n}$, $\vec{n} \in \mathbb{Z}^2$, $J_0$ is the Bessel function of the first kind, and the Gaussian factor of width $s$ regularises the point-like beads. 
For $\brink\to\infty$ the sum in \eq{eq:DT_box} can be evaluated in closed form, yielding a theoretical plateau
\begin{align}
    \lim_{\brink\to\infty} \transdiff'(L) &= \frac{\kbt}{8\pi\visc}\left[\ln\left(\frac{L^2}{\ah \swimmerlength}\right) + \ln\left(\frac{4\pi}{\Gamma(\tfrac14)^4}\right) + \frac{\pi}{2}\frac{\swimmerlength^2}{L^2}\right] \, ,
    \label{eq:DT_closed}
\end{align}
to order $\mathcal{O}\left(\swimmerlength^4/L^4\right)$, where the hydrodynamic radius $\ah$ has been substituted in for the regularisation factor $s$. 

To estimate the propulsion speed of a force-free TADPole, we consider a point force $-F\ehat$ applied at the tail, which drives a backflow that is felt by both body monomers, at distances $\dipole \ \swimmerlength$ (back) and $(\dipole+1)\swimmerlength$ (head). Superposing the bead mobilities from above gives
\begin{align}
    v'(\brink) &= \frac{F}{2}\left[\mob_0(\ah,\brink)+\mob_\parallel(\swimmerlength,\brink)\right] \notag \\
        &\qquad - \frac{F}{2}\left[\mob_\parallel(\dipole \ \swimmerlength,\brink)+\mob_\parallel\left( \left[\dipole+1\right]\swimmerlength,\brink\right)\right].
    \label{eq:vswim}
\end{align}
Here, the first term is the speed the body would reach if pulled with the force $F$, while the second term represents the backflow due to the phantom flagellum. \EQ{eq:vswim} has two important implications. Firstly, in the absence of friction, the divergent contributions in both terms cancel, yielding a finite swimming speed
\begin{align}
    \lim_{\brink\to\infty} v' &= \frac{F}{8\pi\visc}\left[\ln\left(\frac{\dipole \left[\dipole+1\right]\,\swimmerlength}{\ah}\right)-\frac12\right],
    \label{eq:vinf}
\end{align}
which is independent of the system size (\fig{fig:SpeedFric}, large $\brink$ plateau). 
Secondly, the role of friction is not only to reduce self-mobility of individual beads but also to screen the backflow once 
$\brink\lesssim \dipole \ \swimmerlength$. 

\subsection{Influence of Brinkman friction on dipolar flows}
\label{sctn:frictiondipole}

The decomposition method \eq{eq:ExtDip} relies on the dipolar component being purely radial. 
However, when friction is non-zero the Stokes equation (\eq{eq:stokeseq}) becomes the Brinkman equation (\eq{eq:brink}), which has a different Green's function, known as the Brinkmanlet~\cite{Leiderman2016}. 
It leads to a flow of
\begin{equation}\label{eq:Brinkpole2d}
\begin{split}
    \vec{u}_\text{dip}^\brink(\vec{r},\ehat) &= \frac{\delta}{2\pi r} \left( \ehat \left(\ehat\cdot\hat{\vec{r}}\right) \left[\frac{r}{\brink} K_1\left(\frac{r}{\brink}\right) + 2 K_2\left(\frac{r}{\brink}\right) - \frac{4\brink^2}{r^2}\right] \right. \\
  & \left. + \hat{\vec{r}} \left[ K_2\left(\frac{r}{\brink}\right) - \frac{2\brink^2}{r^2} - \left(\ehat\cdot\hat{r}\right)^2 \left( \frac{r}{\brink} K_3\left(\frac{r}{\brink}\right) - \frac{8\brink^2}{r^2} \right) \right] \right)
\end{split}
\end{equation}
in 2D, where $\vec{p}$ represents the dipole's orientation, $\delta$ its strength, and $\brink$ represents the Brinkman friction length scale. 
Crucially, the flow is no longer purely radial. 
This results in recirculation loops that give the overall flow profile a characteristic clover shape, which is reproduced in the TADPole model (\fig{fig:brinkpole}). 
However, the decomposition algorithm still allows us to extract a hydrodynamic length scale, as done in the main text. 

The theoretical dipolar flow obtained by adding two colinear Brinkmanlets facing opposite directions is qualitatively very similar to the measured flow around a TADPole subjected to Brinkman friction (\fig{fig:brinkpole}). Pure Stokes dipolar flow is solely radial, pushing fluid towards infinity along the dipole's orientation and attracting fluid from the orthogonal direction. In Brinkman dipoles, recirculation loops appear.
The radial component of the Brinkman dipole flow can be obtained through contraction and azimuthal integration (\fig{fig:brinkpoleTheory}). 
In the $r\gg\brink$ limit, it tends to a power law of -3 (\fig{fig:brinkpoleTheory}, dotted line). In this radial projection, a Stokes force dipole corresponds to a pure power law of -1 (dashed black curve). 
The radial components of Brinkman force dipoles approximate this behaviour up to the corresponding Brinkman length scale (vertical lines).



\bibliography{rsc} 

\end{document}